\documentclass[aps,prl,reprint,amsmath,amssymb,superscriptaddress,longbibliography,floatfix]{revtex4-2}
\usepackage{graphicx}
\usepackage{placeins}
\usepackage{xcolor}
\usepackage{comment}
\usepackage{hyperref}
\hypersetup{colorlinks=true,citecolor=blue,linkcolor=blue,urlcolor=blue}
\newcommand{\dd}{\mathrm{d}}
\newcommand{\Msun}{M_{\odot}}
\newif\ifauthornotes
\authornotestrue

\begin{document}
\setcounter{secnumdepth}{1}
\title{Gravitational waves from the nonspherical collapse of halos in the $\Lambda$CDM Universe}

\author{Albert Escriv\`a}
\email{alberto.escriva@apctp.org}
\affiliation{Asia Pacific Center for Theoretical Physics,
Pohang 37673, Republic of Korea}
\affiliation{Department of Physics,
Pohang University of Science and Technology,
Pohang 37673, Republic of Korea}
\affiliation{Department of Physics,
Nagoya University, Nagoya 464-8602, Japan}

\author{Tomohiro Harada}
\affiliation{Department of Physics,
Rikkyo University, Tokyo 171-8501, Japan}

\author{Kazunori Kohri}
\affiliation{Division of Science, NAOJ,
and SOKENDAI, Mitaka, Tokyo 181-8588, Japan}
\affiliation{Department of Astronomy,
The University of Tokyo, Tokyo 113-0033, Japan}
\affiliation{Theory Center, IPNS, KEK,
Tsukuba, Ibaraki 305-0801, Japan}
\affiliation{Kavli IPMU (WPI), UTIAS,
University of Tokyo, Kashiwa, Chiba 277-8583, Japan}

\author{Takahiro Terada}
\affiliation{Kobayashi-Maskawa Institute for the Origin
of Particles and the Universe (KMI),
Nagoya University, Nagoya 464-8602, Japan}

\author{Chul-Moon Yoo}
\affiliation{Department of Physics,
Nagoya University, Nagoya 464-8602, Japan}
\affiliation{Kobayashi-Maskawa Institute for the Origin
of Particles and the Universe (KMI),
Nagoya University, Nagoya 464-8602, Japan}

\date{\today}

\begin{abstract}
The nonspherical gravitational collapse of matter perturbations generates gravitational waves (GWs), contributing to a stochastic gravitational-wave background. In this work, we investigate the GW emission associated with dark-matter halo formation using $N$-body simulations in a $\Lambda$CDM cosmological background. Initial conditions are imposed during an approximately matter-dominated epoch, while the cosmological expansion and redshift evolution are consistently incorporated throughout the source dynamics. We compute the resulting stochastic GW background over a broad range of halo masses using three prescriptions for counting sources: peaks of the gravitational potential and two halo-abundance models. Assuming a scale-invariant primordial curvature power spectrum normalized to the cosmic microwave background amplitude, $A_s\simeq2.1\times10^{-9}$, we find that the GW spectra peak at $f\sim10^{-17}\,\mathrm{Hz}$, with peak amplitudes from $\mathcal{O}(10^{-22})$ to $\mathcal{O}(10^{-19})$ depending on the counting prescription. Our results provide an estimate of the stochastic GW background generated by the nonspherical collapse of dark-matter halos, establishing a baseline contribution from cosmological structure formation.
\end{abstract}
\maketitle
\section{Introduction}\label{sec:introduction}

Gravitational collapse during cosmological structure formation can generate gravitational waves (GWs) \cite{Carbone2006,DalianisKouvaris2021,Eggemeier2023,Fernandez2024,DalianisKouvaris2024,Escriva2026}. While the radiative quadrupole vanishes in exact spherical symmetry \cite{Thorne1980}, realistic overdense regions generally undergo anisotropic collapse, with contraction proceeding at different rates along their principal axes \cite{GoodmanBinney1983}. The resulting evolution of their shapes and internal dynamics generates a time-dependent mass quadrupole, giving rise to GW emission.

Describing this process becomes particularly challenging once particle trajectories cross. After shell crossing, multiple particle streams coexist at the same spatial position, and the collisionless matter distribution can no longer be characterized by a single-valued velocity field \cite{Pueblas2009,Rampf2021}. Although the Zel'dovich approximation \cite{Zeldovich1970} provides a useful description of the initial particle displacements and velocities, it cannot capture the subsequent nonlinear, multistream evolution. Early estimates of the GW signal from anisotropic collapse during an early matter-dominated epoch employed the Zel'dovich approximation \cite{DalianisKouvaris2021}, while later work used $N$-body simulations to investigate the GW emission associated with violent relaxation following shell crossing \cite{DalianisKouvaris2024,Escriva2026}. An $N$-body approach follows individual particle trajectories, allowing the evolution of the mass quadrupole to be computed throughout successive contractions and the redistribution of matter. Reference~\cite{Escriva2026} developed a semirelativistic implementation of this approach in an Einstein--de Sitter background, demonstrating the importance of post-shell-crossing dynamics through a direct numerical evaluation of the quadrupole components.

For structures forming at later cosmological times, the evolution of the background Universe must also be taken into account. In particular, dark energy modifies the growth of density perturbations and their subsequent nonlinear evolution \cite{Linder2005}, while cosmological expansion redshifts GWs emitted at different stages of the collapse history \cite{Caprini2018}. Consequently, imposing initial conditions during matter domination does not imply that the subsequent evolution and GW emission can be consistently described within a purely matter-dominated background.

In this work, we extend the numerical framework of Ref.~\cite{Escriva2026} to investigate the nonlinear collapse of isolated, nonspherical overdense regions in a spatially flat $\Lambda$CDM cosmology. We retain the particle-based description of the nonlinear dynamics while incorporating the cosmological evolution of the background and the redshifting of GWs throughout the emission history. To construct the resulting stochastic GW background, we compare three population prescriptions. We count peaks of the gravitational potential at fixed smoothing scales using Bardeen--Bond--Kaiser--Szalay (BBKS) statistics~\cite{BBKS1986}, combine the Sheth--Mo--Tormen (SMT) halo abundance with a measured emission duration~\cite{ShethTormen1999,ShethMoTormen2001}, and weight a present-day excursion-set-peaks (ESP) population by the energy emitted by its sources~\cite{Paranjape2013}. Our primary objective is to quantify the amplitude and spectral properties of the stochastic GW background generated by the nonspherical gravitational collapse of dark-matter halos in a standard $\Lambda$CDM cosmology. In particular, we investigate the GW signal arising from a scale-invariant primordial curvature power spectrum normalized to the CMB amplitude \cite{Planck2020}, without requiring enhanced primordial fluctuations or nonstandard early-Universe cosmological epochs.

\section{Setting and method}\label{sec:settings}

\begin{figure}[t]
\centering\includegraphics[width=\columnwidth]{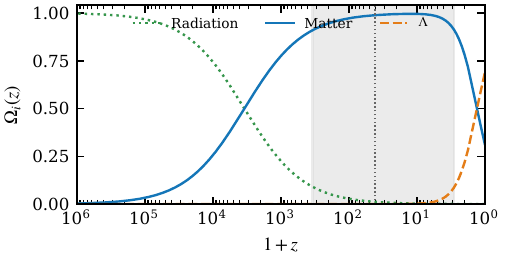}
\caption{Background density fractions versus $1+z$. The shaded interval
satisfies $(\rho_r+\rho_\Lambda)/\rho_m\leq0.1$. The nominal starting
epoch of the simulations shown here corresponds to $1+z=41$.}
\label{fig:background}
\end{figure}

We employ the semirelativistic $N$-body framework developed in Ref.~\cite{Escriva2026} to follow the nonlinear gravitational collapse of nonspherical matter overdensities and compute the associated GW emission. The main extension with respect to our previous work consists of replacing the Einstein--de Sitter background with a spatially flat radiation--matter--$\Lambda$ cosmology, allowing us to account for the evolution of the Universe throughout the collapse process. The background expansion is governed by
\begin{equation}
 H^2(a)=H_0^2\left(\Omega_r a^{-4}+\Omega_m a^{-3}
                              +\Omega_\Lambda\right),
 \label{eq:friedmann}
\end{equation}
where $a(t_0)=1$ and $\Omega_r+\Omega_m+\Omega_\Lambda=1$. We adopt the cosmological parameters $H_0=67.4\,\mathrm{km\,s^{-1}\,Mpc^{-1}}$, $\Omega_m=0.315$, and $\Omega_b=0.049$, together with the standard radiation contribution, consistent with CMB observations \cite{Planck2020}. Further details of the numerical implementation are provided in Appendices~\ref{app:growth}--\ref{app:radiation}. For a patch of mass $M$, the Lagrangian radius is the
comoving radius of a sphere enclosing the same mass at
the mean cosmic matter density,
$R_L=[3M/(4\pi\bar\rho_{m0})]^{1/3}$,
where $\bar\rho_{m0}=3H_0^2\Omega_m/(8\pi G)$ is the present-day mean matter density. Initial conditions are set within the matter-dominated interval shown in
Fig.~\ref{fig:background}, and we follow the emission into the
$\Lambda$-dominated era if the patches remain active.

We normalize the linear growth factor $D(a)$ to $D(1)=1$ and denote by
$\delta_{L,0}$ the density contrast extrapolated linearly to today.
Then $\delta_L(a)=D(a)\delta_{L,0}$, and the initial contrast is
$\delta_{\rm ref}=D(a_{\rm ref})\delta_{L,0}$.
The figures label each patch by its simulation amplitude
$\delta_{0,\rm MD}$, the contrast extrapolated to $a=1$ with the
matter-era growing mode (Appendix~\ref{app:growth}), so that
$\delta_{L,0}=g_0\,\delta_{0,\rm MD}$ with $g_0\simeq0.7881$ for our cosmology.
The growing mode obeys
\begin{equation}
 \ddot D+2H\dot D
 -\frac32H_0^2\Omega_m a^{-3}D=0.
\end{equation}
Overdots denote derivatives with respect to cosmic proper time $t$. Radiation contributes to $H(a)$ and is taken to be homogeneous in the
growth equation. Appendix~\ref{app:growth} gives the analytic
matter--$\Lambda$ solution~\cite{Rampf2022} and the growing mode used
to initialize the integration during radiation domination.

Let $\lambda_1\geq\lambda_2\geq\lambda_3$ be the eigenvalues of the
deformation tensor extrapolated linearly to today. In its principal-axis
frame, $q_{L,i}$ is the comoving Lagrangian coordinate of a particle in
the undeformed sphere. The Zel'dovich approximation~\cite{Zeldovich1970}
gives its comoving position and peculiar velocity at the starting epoch,
\begin{equation}
 \begin{aligned}
 x_i&=(1-D\lambda_i)q_{L,i},\\
 v_{{\rm pec},i}&=-a\dot D\lambda_i q_{L,i}.
 \end{aligned}
 \label{eq:za}
\end{equation}
This map deforms the sphere into an ellipsoid. From that point on,
the $N$-body equations follow the particles, including through shell
crossing. We initialize the particles while the patch is still expanding,
before its shortest axis reaches turnaround. We apply
Eq.~\eqref{eq:za} at $a_{\rm ref}=(1+z_{\rm ref})^{-1}$,
normally with $z_{\rm ref}=40$. For more strongly deformed
patches we start earlier, as described in Appendix~\ref{app:growth}.
The subsequent evolution through turnaround and collapse is
followed by the $N$-body simulation.

We compute the GW emission from the trace-free mass quadrupole of
the patch~\cite{Thorne1980}. Let $m_A$ be the mass of particle $A$ and
$\boldsymbol y_A=a\boldsymbol x_A-\boldsymbol R_{\rm CM}$ its physical
position relative to the center of mass. The quadrupole and the
instantaneous GW luminosity are
\begin{equation}
 \begin{aligned}
 Q_{ij}&=\sum_A m_A\left(y_{Ai}y_{Aj}-\frac{\delta_{ij}}3|\boldsymbol y_A|^2\right),\\
 P_{\rm GW}&=\frac{G}{5c^5}\sum_{ij}(\dddot{Q}_{ij})^2.
 \end{aligned}
 \label{eq:quadrupole}
\end{equation}
Differentiating the physical quadrupole brings in $H$, $\dot H$, and
$\ddot H$, as well as derivatives of the peculiar force in
Eq.~\eqref{eq:force}. An order-of-magnitude estimate of the GW energy
emitted during nonspherical collapse is given in
Appendix~\ref{app:Analytic}. Following Ref.~\cite{Escriva2026}, we define
$t_{99}$ for each source as the time by which it has radiated $99\%$
of the source-frame GW energy in its full stored record. We integrate
up to $t_c=\min(t_{99},t_0)$, where $t_0$ is the present cosmic time.
A source still radiating today thus contributes the energy it has
already emitted.

A wave emitted at time $t$ with frequency $f_{\rm e}$ is observed
today at $f_0=f_{\rm e}/[1+z(t)]=a(t)f_{\rm e}$. We apply this
redshift at each emission time along the particle history.

We define the conformal time measured from the
beginning of the simulation as
\[
 u(t)=\int_{t_i}^{t}\frac{\dd t'}{a(t')},
\]
where $t_i=t_{\rm ref}=t(z_{\rm ref})$ is the initial
cosmic time of each simulation.

For wavelengths well inside the Hubble radius,
freely propagating GWs oscillate with a phase
proportional to conformal time and their amplitude
decays as $a^{-1}$~\cite{Caprini2018}.
Within this approximation, the redshift of the
emitted energy, $\dd E_0=a(t)\,\dd E_{\rm e}$,
together with $\dd u=\dd t/a(t)$, gives
\[
 \frac{\dd E_0}{\dd u}
 =a^2(t)P_{\rm GW}(t)
 =\frac{G}{5c^5}\sum_{ij}g_{ij}^2(u),
\]
where $g_{ij}(u)=a(t)\dddot{Q}_{ij}(t)$.
Assuming coherent propagation throughout each source
history, we Fourier transform $g_{ij}(u)$ with
respect to conformal time. Using
$g_{ij}\,\dd u=\dddot{Q}_{ij}\,\dd t$, we obtain
the GW energy per logarithmic interval of observed
frequency,
\begin{equation}
 \mathcal E_0(f_0;\theta)=\frac{2Gf_0}{5c^5}\sum_{ij}
 \left|\int_{t_i}^{t_c}\dd t\,\dddot{Q}_{ij}(t;\theta)
 e^{-2\pi if_0u(t)}\right|^2.
 \label{eq:observer}
\end{equation}
Here $\theta=(M,\lambda_1,\lambda_2,\lambda_3)$
specifies the initial patch and determines the
quadrupole evolution and the integration limits.

Integrating over all positive frequencies gives the total energy after
cosmological redshift. By Parseval's identity,
\[
 \int_0^\infty \mathcal E_0(f_0;\theta)\,\dd\ln f_0
 =\int_{t_i}^{t_c} a(t)P_{\rm GW}(t)\,\dd t .
\]
For a source that emits over a short interval around redshift
$z_{\rm e}$, we may take $a(t)\simeq a_{\rm e}=(1+z_{\rm e})^{-1}$
during emission. Equation~\eqref{eq:observer} then gives
\[
 \mathcal E_0(f_0)\simeq
 a_{\rm e}\,\mathcal E_{\rm e}(f_0/a_{\rm e}),
\]
where $\mathcal E_{\rm e}=\dd E_{\rm e}/\dd\ln f_{\rm e}$ is the
source-frame energy spectrum. This is the single-source redshift
factor in Phinney's expression for the gravitational-wave
background~\cite[Eq.~(5)]{Phinney2001}.

Finally, the quadrupole approximation employed in our calculation assumes weak gravitational fields and nonrelativistic particle velocities, with characteristic source sizes much smaller than the emitted GW wavelengths and characteristic emission frequencies well above the cosmological expansion rate. In Appendix~\ref{app:source}, we examine the validity of these assumptions and show, in particular, that the particle velocities typically remain well below the speed of light, supporting the applicability of the numerical framework to the collapse configurations considered here.

\section{Statistical methodology}\label{sec:statistics}
We assume Gaussian primordial curvature perturbations with a
scale-independent dimensionless power spectrum,
$\mathcal P_\zeta(k)=A_s=2.1\times10^{-9}$, over the integration band
$10^{-6}\,\mathrm{Mpc}^{-1}\leq k\leq10^4\,\mathrm{Mpc}^{-1}$. Although CMB observations favor a slightly red-tilted
primordial spectrum, $n_s=0.9649\pm0.0042$~\cite{Planck2020},
we adopt a scale-invariant spectrum as a simple benchmark
to investigate the GW signal from structure formation
without invoking any enhancement of primordial fluctuations
on small scales. As we will see, the dominant contribution
arises from galaxy-cluster mass scales, whose corresponding
BBKS smoothing wavenumbers are relatively close to the CMB
pivot scale, $k_*=0.05\,\mathrm{Mpc}^{-1}$. Using the Eisenstein--Hu no-wiggle transfer function
$T(k)$~\cite{EisensteinHu1998}, the linear matter spectra in the
simulation and present-day normalizations are
\begin{equation}
 \begin{aligned}
 \mathcal P_{\delta,\rm MD}(k)
 &=\left[\frac{2c^2 k^2 T(k)}{5\Omega_m H_0^2}\right]^2
   \mathcal P_\zeta(k),\\
 \mathcal P_{\delta,0}(k)&=g_0^2\,\mathcal P_{\delta,\rm MD}(k),
 \qquad g_0\simeq0.7881 .
 \end{aligned}
 \label{eq:transfer}
\end{equation}
We use the present-day normalization below, consistent with $D(1)=1$.

For a source-number measure $\dd\mathcal N(\theta)$ per unit comoving
volume, the present-day background is the sum of the redshifted source
energies~\cite{Phinney2001},
\begin{equation}
 \Omega_{\rm GW}(f_0)=\frac{1}{\rho_{c,0}}
 \int\dd\mathcal N(\theta)\,\mathcal E_0(f_0;\theta),
 \label{eq:population}
\end{equation}
where $\rho_{c,0}=3H_0^2c^2/(8\pi G)$ is the present critical energy
density. Equation~\eqref{eq:observer} includes the redshift in
$\mathcal E_0$. We evaluate Eq.~\eqref{eq:population} with three
alternative prescriptions for counting sources.

For the BBKS calculation we count maxima of $F=-\Psi$, where $\Psi$ is
the displacement potential and $\delta_{L,0}=-\nabla^2 F$ in comoving
coordinates~\cite{Escriva2026}. Thus a maximum of $F$ is a potential
minimum of $\Psi$. We consider potential minima because they correspond to converging peculiar velocities along all three principal axes in the Zel'dovich approximation. At each patch mass $M$ we smooth on the Lagrangian
scale $R=R_L(M)$ with the sharp-$k$ window $W(kR)=\Theta(1-kR)$.
The BBKS spectral moments therefore have upper integration limit
$k_{\rm upper}(M)=\min[10^4\,\mathrm{Mpc}^{-1},R_L^{-1}(M)]$. Here $\sigma_{1,F}^2=\langle|\nabla F|^2\rangle$ and
$\sigma_{2,F}^2=\langle(\nabla^2 F)^2\rangle$ are the
spectral moments of the smoothed potential. In particular,
$\sigma_{2,F}$ is the rms linear density contrast at the
present epoch. Their explicit dependence on the power
spectrum is given in Appendix~\ref{app:statistics}.

We integrate over the height of the potential peak and retain its
normalized curvature $x=\delta_{L,0}/\sigma_{2,F}$, ellipticity $e$,
and prolateness $p$. The ordered deformation eigenvalues that enter
Eq.~\eqref{eq:za} are
\begin{equation}
 (\lambda_1,\lambda_2,\lambda_3)=\frac{\delta_{L,0}}3
 (1+3e+p,\,1-2p,\,1-3e+p).
 \label{eq:eigenvalues}
\end{equation}
At fixed $R$, the comoving peak number density is~\cite{BBKS1986}
\begin{equation}
 \begin{aligned}
 \frac{\dd n_R}{\dd x\,\dd e\,\dd p}
 &=\frac{C}{R_*^3}\,x^8\,\mathcal W(e,p)\\
 &\quad\times\exp\!\left[-\frac{x^2}{2}(1+15e^2+5p^2)\right],
 \end{aligned}
 \label{eq:bbks-density}
\end{equation}
where $C=9\cdot5^{5/2}/[(2\pi)^2\sqrt{2\pi}]$,
$R_*=\sqrt{3}\,\sigma_{1,F}/\sigma_{2,F}$, and
\begin{equation}
 \mathcal W(e,p)=e(e^2-p^2)(1-2p)\big[(1+p)^2-9e^2\big].
 \label{eq:bbks-shape}
\end{equation}
The potential-peak domain is $x>0$, $0<e<1/2$, and $\max(-e,3e-1)<p<e$.
The contribution from this smoothing scale is
\begin{equation}
 \begin{aligned}
 \Omega_{\rm BBKS}^{(R)}(f_0)&=\frac{1}{\rho_{c,0}}
 \int_{\mathcal H_R}\!\dd x\,\dd e\,\dd p\\
 &\quad\times\frac{\dd n_R}{\dd x\,\dd e\,\dd p}\,
 \mathcal E_0(f_0;M,x,e,p).
 \end{aligned}
 \label{eq:bbks-fixed}
\end{equation}
Here $\mathcal H_R$ is the amplitude and shape domain covered by the
simulations. We use the BBKS number density over the simulated
domain without renormalizing it for the unsampled
regions of $(x,e,p)$. In general, the mass $M$ should also be treated as
a statistical variable, requiring an additional
prescription for assigning peaks to logarithmic
mass intervals. Here, we adopt a simple estimate
in which we assign equal weight to each of the
thirteen smoothing scales, separated by
$\Delta\ln M=\ln 10$. The resulting spectrum is
\begin{equation}
 \Omega_{\rm BBKS}(f_0)
 =\sum_{i=3}^{15}\Omega_{\rm BBKS}^{(R_i)}(f_0),
 \qquad R_i=R_L(10^iM_\odot).
 \label{eq:bbks}
\end{equation}
This prescription retains the mass dependence of
both the peak abundance and the GW emission.
However, peaks identified at different smoothing
scales may correspond to overlapping regions,
and the resulting normalization depends on the
adopted mass sampling.

Mass enters Eq.~\eqref{eq:bbks-fixed} in two ways. Increasing $M$
increases $R_L$ and lowers the cutoff $k_{\rm upper}=1/R_L$. This changes
the number density of peaks through $R_*^{-3}(M)$ in
Eq.~\eqref{eq:bbks-density}. The source energy also depends on $M$ through the quadrupole
and the collapse history. At fixed $x$, the amplitude is $\delta_{L,0}=x\sigma_{2,F}(M)$. Thus peaks with the
same $x$ and shape at two different masses can collapse at different
times. We use the simulated energy spectrum for each patch in
Eq.~\eqref{eq:bbks-fixed}. The scaling for homologous collapse
during matter domination is derived in Appendix~\ref{app:statistics},
Eq.~\eqref{eq:population_mass_scaling}.

For comparison, the Sheth--Mo--Tormen (SMT) abundance gives the number
of halos per comoving volume and logarithmic mass
interval~\cite{ShethTormen1999,ShethMoTormen2001},
\begin{equation}
 \begin{aligned}
 n_{\rm SMT}(M,t)&=\frac{\bar\rho_{m0}}{M}
 \left|\frac{\dd\ln\sigma_{\rm TH}}{\dd\ln M}\right|f_{\rm SMT}(\nu),\\
 \nu&=\frac{\delta_c}{D(a(t))\sigma_{\rm TH}(M)} .
 \end{aligned}
 \label{eq:st}
\end{equation}
Here $\sigma_{\rm TH}$ is the present-day linear rms density
contrast smoothed with a real-space top-hat window, $\delta_c=1.686$, and $f_{\rm SMT}(\nu)$ is the halo
multiplicity function given in Appendix~\ref{app:halo}. Then we adopt the following estimation of the halo formation event rate:
\begin{equation}
 \mathcal R_{\rm SMT}(M,t;\theta)
 =\frac{n_{\rm SMT}(M,t)}{\tau_{\rm meas}(\theta)},\qquad
 \tau_{\rm meas}=t_{99}-t_{01}.
 \label{eq:st_rate}
\end{equation}
The times $t_{01}$ and $t_{99}$ enclose $1\%$ and $99\%$ of the
source-frame GW energy emitted over the full stored record. The
abundance fit alone gives no event rate. Here we assume the conversion
in Eq.~\eqref{eq:st_rate} and identify the event time $t_f$ with
$t_{99}$. The resulting spectrum is
\begin{equation}
 \begin{aligned}
 \Omega_{\rm SMT}(f_0)&=\frac{1}{\rho_{c,0}}
 \int\dd\ln M\int_{\mathcal T_{\mathcal H}(M)}\dd t_f\\
 &\quad\times\left\langle\mathcal R_{\rm SMT}(M,t_f;\theta)
 \,\mathcal E_0(f_0;\theta)\right\rangle_{M,t_{99}=t_f,\mathcal H}.
 \end{aligned}
 \label{eq:smt}
\end{equation}
At fixed mass and completion time $t_f$, we average over the simulated
amplitudes and shapes with $t_{99}=t_f$, each weighted by its BBKS peak
density (Appendix~\ref{app:halo}). We use logarithmic mass bins and
integrate only over completion times $t_f\leq t_0$ reached by at least
one simulated source, denoted by $\mathcal T_{\mathcal H}(M)$. Of the 24,677 simulated
configurations used for BBKS and SMT, 12,465 reach $t_{99}$ by today.
The BBKS integral also includes the GW energy already emitted by the
remaining configurations through $t_0$.

The excursion-set-peaks (ESP) estimate~\cite{Paranjape2013} instead selects
the population of halos present today. Its abundance
$\Phi_{\rm ESP}(M,z=0)=\dd n_{\rm ESP}/\dd\ln M$ uses top-hat smoothing for
the mass and Gaussian smoothing for density-peak derivatives, with matched
filter scales. The stochastic barrier is
$B=1.686+\beta\sigma_{\rm TH}$,
where $\beta$ is lognormal with mean $0.5$ and variance $0.25$.
These barrier parameters are taken from the ESP calibration against
simulated halo abundances, not fitted to our GW calculation.
The upcrossing condition uses the slope of the top-hat-smoothed density;
like Ref.~\cite{Paranjape2013}, it approximates the first crossing locally. We sample the top-hat deformation tensor
$S^{\rm TH}$ jointly with the density peak. Its trace equals the
linearly extrapolated density contrast on the same mass scale,
$\operatorname{tr}S^{\rm TH}=\delta_{\rm TH,0}$. Individual eigenvalues
can be negative.
The density-peak weight is already part of this joint measure, so we
do not multiply it by the potential-peak density of
Eq.~\eqref{eq:bbks-density}.
\begin{equation}
 \begin{aligned}
 \Omega_{\rm ESP}(f_0)&=\frac1{\rho_{c,0}}
 \int_{\ln M_{\min}}^{\ln M_{\max}}\dd\ln M\\
 &\quad\times\Phi_{\rm ESP}(M,0)\,
 \overline{\mathcal E}_{0,\rm ESP}(M,f_0),
 \end{aligned}
 \label{eq:esp}
\end{equation}
where $\overline{\mathcal{E}}_{0,\rm ESP}(M,f_0)$ is the effective mean redshifted energy spectrum of the ESP population. At each simulated mass $M_i$, it is given by
\begin{equation}
\overline{\mathcal{E}}_{0,\rm ESP}(M_i,f_0)
=\frac{\rho_{c,0}I_i(f_0)}
{\Phi_{\rm ESP}(M_i,0)},
\end{equation}
where $I_i(f_0)$ is defined in Appendix~\ref{app:halo}.
The mass integration extends from
$M_{\min}=10^3M_\odot$ to $M_{\max}=10^{15}M_\odot$.
Each selected patch is counted once, with the GW energy it emits up to $\min(t_{99},t_0)$. Unlike the SMT estimate in Eq.~\eqref{eq:smt},
Eq.~\eqref{eq:esp} contains no division by the emission duration and no
integral over formation times. It therefore describes only the halos present
today and omits earlier progenitors that have since merged into larger halos.
Each halo is modeled as an isolated patch whose initial shape is a uniformly
deformed ellipsoid, which is an additional assumption of the source model.
The $496$ simulated sources cover sixteen masses, each sampled in four
statistical replicates (Appendix~\ref{app:halo}). The upper limit
$M_{\max}=10^{15}M_\odot$ is a choice rather than a convergence result; the
contribution of heavier halos is discussed in Sec.~\ref{sec:results}.

\section{Numerical results}\label{sec:results}
We use $N=3000$ particles in our numerical simulations, with comoving force softening $\epsilon=0.05R_L$.
In Ref.~\cite{Escriva2026}, increasing the particle
number from $N=3000$ to $N=9000$ at fixed softening
changed the peak amplitude and peak frequency of the
GW spectrum by approximately $0.3\%$ and $0.2\%$,
respectively, for the configuration tested.

\begin{figure}[t]
\centering\includegraphics[width=\columnwidth]{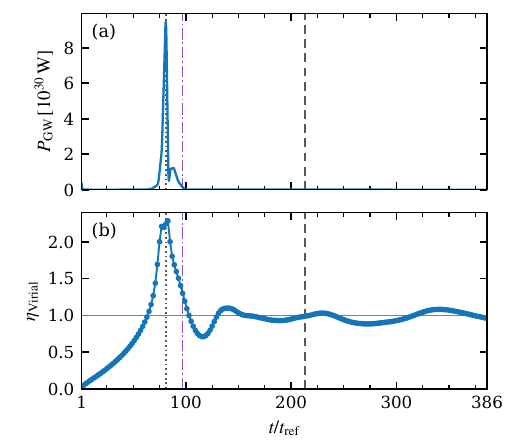}
\caption{GW luminosity (top) and virial ratio $\eta_{\rm Virial}$ (bottom) for a $10^{15}M_\odot$ patch with $N=3000$, $\delta_{0,\rm MD}=4$, $e=0.175$, $p=-0.061$ and $z_{\rm ref}=40$. In units of $t_{\rm ref}$, vertical lines mark peak emission at $80.91$ (dotted), $t_{99}=96.81$ (dash-dotted) and today at $213.41$ (dashed).}
\label{fig:emission}
\end{figure}

Figure~\ref{fig:emission} follows the collapse of a $10^{15}M_\odot$
patch with $N=3000$ particles. The GW luminosity peaks at
$t/t_{\rm ref}=80.91$, shortly before the physical rms radius reaches
its first minimum at $83.24$. By $t/t_{\rm ref}=96.81$, the patch has
emitted $99\%$ of its recorded GW energy. The virial ratio (see Appendix~\ref{app:dynamics} for the definition of the virial ratio) continues
to evolve after the burst, falling from about $2.3$ near maximum
compression to unity at $t/t_{\rm ref}\simeq103$.

\begin{figure}[t]
\centering\includegraphics[width=\columnwidth]{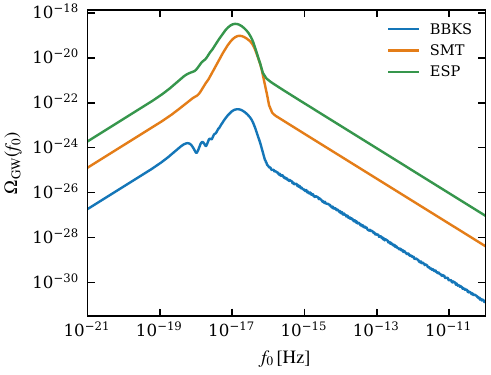}
\caption{Population spectra from the BBKS sum over thirteen smoothing scales [Eq.~\eqref{eq:bbks}], the SMT rate prescription [Eq.~\eqref{eq:smt}], and the present-day ESP population [Eq.~\eqref{eq:esp}].}
\label{fig:population}
\end{figure}

Figure~\ref{fig:population} compares the three population estimates. Their maxima are
\begin{align}
 (\Omega_{\rm pk},f_{0,\rm pk})_{\rm BBKS}&=(5.17\times10^{-23},1.40\times10^{-17}\,\mathrm{Hz}),\\
 (\Omega_{\rm pk},f_{0,\rm pk})_{\rm SMT}&=(9.55\times10^{-20},1.59\times10^{-17}\,\mathrm{Hz}),\\
 (\Omega_{\rm pk},f_{0,\rm pk})_{\rm ESP}&=(3.24\times10^{-19},1.22\times10^{-17}\,\mathrm{Hz}).
\end{align}

The SMT curve relies on the assumption in Eq.~\eqref{eq:st_rate} that the halo abundance divided by the emission duration gives the event rate.
Because the completion times are measured from the simulations, changing the amplitude sampling also changes the SMT spectrum.
The SMT amplitude is also sensitive to the spacing of the mass samples.
Keeping all thirteen values of the mass integrand fixed and interpolating
its logarithm linearly in $\ln M$ gives a peak of $5.07\times10^{-20}$,
compared with $9.55\times10^{-20}$ for the adopted mass bins. The peak
frequency changes from $1.59\times10^{-17}$ to $1.65\times10^{-17}\,\mathrm{Hz}$. For ESP, sampling the population at fixed masses gives a $5.0\%$ spread at the peak (Appendix~\ref{app:halo}).

Comparing the maxima of the three spectra, we find
$\Omega_{\rm SMT}^{\rm pk}/\Omega_{\rm BBKS}^{\rm pk}
\simeq 1.85\times10^3$ and
$\Omega_{\rm ESP}^{\rm pk}/\Omega_{\rm BBKS}^{\rm pk}
\simeq 6.28\times10^3$. The three calculations use the same
model for the dynamics of a patch, but count different populations.
Our BBKS calculation counts minima of the smoothed displacement
potential. A maximum of the smoothed density need not coincide
with such a minimum. For example, at the smoothing radius
corresponding to $10^{14}M_\odot$, the total comoving density of
potential minima is $3.6\times10^{-7}\,\mathrm{Mpc}^{-3}$.
At the same mass, the present-day SMT abundance is
$2.2\times10^{-5}\,\mathrm{Mpc}^{-3}$ per unit $\ln M$. The BBKS amplitude refers to the sum over the thirteen adopted
smoothing scales.

\begin{figure}[t]
\centering\includegraphics[width=\columnwidth]{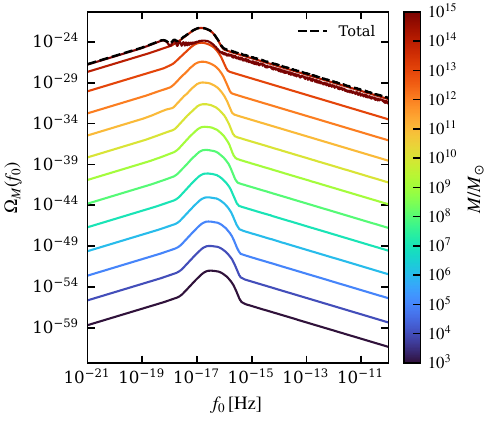}
\caption{Contributions of the thirteen BBKS smoothing scales for the flat primordial spectrum. Each colored curve includes its fixed-scale amplitude and shape weights; the dashed curve is their sum, Eq.~\eqref{eq:bbks}.}
\label{fig:mass-resolved-spectrum}
\end{figure}

Figure~\ref{fig:mass-resolved-spectrum} shows the thirteen BBKS contributions. The $10^{14}M_\odot$ scale supplies $ 95.90\%$ of the total at its maximum. The individual mass contributions peak between $ 1.40\times10^{-17}$ and $ 3.08\times10^{-17}\,\mathrm{Hz}$. These are maxima of the population-weighted curves. Maxima near the Hubble frequency, where $f_0\sim H_0/(2\pi)\simeq
3.48\times10^{-19}\,\mathrm{Hz}$, lie outside the validity of our propagation prescription. The sensitivity to the amplitude sampling is discussed in Appendix~\ref{app:statistics}. The accuracy of the interpolated source response also depends on the finite particle number, shape sampling and record duration.

At $10^{15}M_\odot$, extending and refining the
amplitude sampling shifts the spectral maximum from
$5.67\times10^{-19}\,\mathrm{Hz}$ to
$1.88\times10^{-17}\,\mathrm{Hz}$.
The higher-frequency maximum is dominated by rare,
large-amplitude perturbations that have undergone
substantial contraction by today.
This mass scale contributes $2.57\%$ at the maximum
of the summed spectrum. To assess the dependence on the primordial spectral
tilt, we repeated the BBKS calculation with
$n_s=0.9649$~\cite{Planck2020}, keeping $A_s$ fixed
at $k_*=0.05\,\mathrm{Mpc}^{-1}$. The peak amplitude
decreases by $7.5\%$, while the peak frequency remains
unchanged within our frequency resolution. This weak
dependence reflects the proximity of the dominant
smoothing wavenumbers to the CMB pivot scale. The $10^{14}M_\odot$ bin also dominates the SMT spectrum,
contributing $96.1\%$ at its maximum. The ESP signal is weighted
toward higher masses: at its maximum, $62.5\%$ comes from
$10^{14.75}M_\odot < M < 10^{15}M_\odot$, the highest mass
interval in our calculation (Fig.~\ref{fig:smt-esp-mass-contributions}). These results highlight the importance of massive galaxy clusters in determining the gravitational-wave background from cosmological structure formation.

The infrared and ultraviolet tails depend on the waveform window and are
not extrapolated to detector bands. Predicting CMB signatures would
require the time-dependent tensor field and its transfer function, which
go beyond the energy spectra computed here~\cite{Carbone2006,LiCooray2006}.

\section{Conclusions}\label{sec:conclusions}
In this work, we have calculated gravitational-wave emission from
isolated nonspherical collapsing patches in a
$\Lambda$CDM background. Initial conditions are imposed during
matter domination, while the subsequent evolution
includes the changing cosmological background.
Cosmological redshift is applied along each source
history. The emission is concentrated around a strong
burst followed by weaker oscillations, and the resulting
three population spectra peak between
$1.22\times10^{-17}$ and $1.59\times10^{-17}\,\mathrm{Hz}$.

For the flat primordial spectrum, the BBKS sum peaks at
$f_0\simeq1.40\times10^{-17}\,\mathrm{Hz}$ with
$\Omega_{\rm GW}\simeq5.17\times10^{-23}$. At this frequency,
the $10^{14}\Msun$ scale supplies $95.90\%$ of the thirteen-scale sum,
and the $10^{15}\Msun$ scale supplies $2.57\%$. Each contribution
depends on the GW energy emitted by a patch and on its peak abundance. For homologous, nonrelativistic sources at fixed
initial deformation and collapse epoch, the quadrupole
estimate gives $E_{\rm GW}\propto M^{10/3}$.

Both halo-based estimates have higher peaks. SMT gives
$\Omega_{\rm GW}\simeq9.55\times10^{-20}$ when the halo abundance is converted
into an event rate using the measured emission duration. ESP gives
$\Omega_{\rm GW}\simeq3.24\times10^{-19}$ when each member of the
present-day halo population is counted once.

This work provides an order-of-magnitude estimate of the gravitational-wave
background from nonspherical halo collapse in a $\Lambda$CDM Universe,
based on semirelativistic $N$-body simulations sampled over initial shapes
and amplitudes. It offers a reference for future studies with more
complete models of structure formation.

\section*{Acknowledgments}
We thank Misao Sasaki for valuable discussions. This work was in part supported by the APCTP Junior Research Group Leader program (A.E.), and JSPS KAKENHI Grant Nos. JP26K17141 (A.E.), JP24K07027 (T.H., K.K., and C.Y.), JP25K07281 (C.Y.), and JP26H00403 (T.T.).

\clearpage
\appendix
\raggedbottom
\counterwithin{figure}{section}
\renewcommand{\thefigure}{\thesection\arabic{figure}}
\renewcommand{\theHfigure}{appendix.\Alph{section}.\arabic{figure}}

\makeatletter
\newcommand{\appendixfigurecaption}{\def\@captype{figure}\caption}
\makeatother
\twocolumngrid

\section{Derivation of Analytical Approximate Formulas for the LSS-induced GWs}\label{app:Analytic}

In this appendix, we provide an analytical estimate of the amplitude of gravitational waves (GWs) generated by the nonspherical gravitational collapse associated with large-scale structure (LSS) formation. In the quadrupole approximation, the GW luminosity, as given in Eq.~(\ref{eq:quadrupole}), is expressed as
\begin{equation}
    P_{\mathrm{GW}} \equiv \dot{E}_{\mathrm{GW}}
    = \frac{G}{5c^5}\sum_{i,j}\left(\dddot{Q}_{ij}\right)^2,
    \label{eq:lss_gw_luminosity}
\end{equation}
where $E_{\mathrm{GW}}$ is the energy emitted in GWs, and $Q_{ij}$ denotes the trace-free mass quadrupole moment. For a collapsing region of mass $M$ and characteristic physical radius $R$, the quadrupole moment can be estimated as
\begin{equation}
    Q_{ij} = \int d^3x\,\rho(\boldsymbol{x})
    \left(x_i x_j-\frac{1}{3}\delta_{ij}|\boldsymbol{x}|^2\right)
    \sim \epsilon_{\mathrm{ani}}MR^2,
    \label{eq:lss_quadrupole}
\end{equation}
where $\epsilon_{\rm ani}$ characterizes the
departure of the mass distribution from spherical
symmetry. During gravitational collapse, the
anisotropy evolves as the principal axes contract
at different rates. For illustrative purposes,
we adopt $\epsilon_{\rm ani}\sim 0.1$ in the
following estimate.

The characteristic dynamical timescale of the collapsing region is given by
\begin{equation}
    t_{\mathrm{dyn}} \sim \left(\frac{R^3}{GM}\right)^{1/2}.
    \label{eq:lss_dynamical_timescale}
\end{equation}
Assuming that the quadrupole moment varies appreciably over this timescale, its third time derivative can be approximated as
\begin{equation}
    \dddot{Q}_{ij} \sim \frac{\epsilon_{\mathrm{ani}}MR^2}{t_{\mathrm{dyn}}^3}.
    \label{eq:lss_quadrupole_derivative}
\end{equation}
Substituting Eqs.~\eqref{eq:lss_dynamical_timescale} and \eqref{eq:lss_quadrupole_derivative} into Eq.~\eqref{eq:lss_gw_luminosity}, and neglecting numerical factors associated with the tensor contraction, we obtain the scaling
\begin{equation}
    P_{\mathrm{GW}} \sim \epsilon_{\mathrm{ani}}^2
    \frac{G^4M^5}{c^5R^5}.
    \label{eq:lss_gw_power_scaling}
\end{equation}
The total energy emitted in GWs during the collapse is then estimated as $E_{\mathrm{GW}}\sim P_{\mathrm{GW}}t_{\mathrm{dyn}}$. Consequently, the fraction of the rest-mass energy converted into GWs is approximately
\begin{equation}
    \frac{E_{\mathrm{GW}}}{Mc^2}
    \sim \epsilon_{\mathrm{ani}}^2
    \left(\frac{GM}{Rc^2}\right)^{7/2}.
    \label{eq:lss_gw_efficiency}
\end{equation}

The strong dependence on the compactness makes
the GW emission particularly sensitive to the
maximum compression reached during collapse.
For instance, at fixed mass and anisotropy,
reducing the characteristic radius by a factor
of two increases the estimated radiated energy
by a factor of $2^{7/2}\simeq 11$.
The characteristic radius during the main GW
burst can differ substantially from the final
virial radius of the halo. Following the particle
dynamics through shell crossing and subsequent
contractions is therefore important for estimating
the emitted energy. To estimate the corresponding GW background, we define $\Omega_m\equiv\rho_m/\rho_{\mathrm{tot}}$, where $\rho_m$ and $\rho_{\mathrm{tot}}$ denote the matter and total energy densities, respectively. Assuming, for an order-of-magnitude estimate, that a substantial fraction of the matter participates in collapse with the characteristic parameters specified above, we find
\begin{align}
    \Omega_{\mathrm{GW}}^{\mathrm{LSS}}
    &\sim \frac{\rho_m}{\rho_{\mathrm{tot}}}
    \frac{E_{\mathrm{GW}}/V}{Mc^2/V}
    \nonumber\\
    &\sim \Omega_m\frac{P_{\mathrm{GW}}t_{\mathrm{dyn}}}{Mc^2}
    \nonumber\\
    &\sim \Omega_m\epsilon_{\mathrm{ani}}^2
    \left(\frac{GM}{Rc^2}\right)^{7/2},
    \label{eq:lss_gw_abundance}
\end{align}
where $V$ is a representative volume. Thus, the GW abundance depends strongly on the compactness of the collapsing region, $\mathcal{C}\equiv GM/(Rc^2)$.

The compactness is related to the characteristic virial velocity $v_{\mathrm{vir}}$ through the virial relation or the initial density perturbation $\delta$ at the scale,
\begin{equation}
    \mathcal{C} \sim \delta \sim \left(\frac{v_{\mathrm{vir}}}{c}\right)^2
    \sim {\cal O}(10^{-6}) - {\cal O}(10^{-4}).
    \label{eq:lss_compactness}
\end{equation}
This quantity also characterizes the depth of the dimensionless gravitational potential. For density perturbations evaluated near horizon crossing, the density contrast and the curvature perturbation are related up to transfer and numerical factors; the density contrast of a virialized object itself should not be identified with its compactness.

Taking $\Omega_m\sim 0.3$ and $\epsilon_{\mathrm{ani}}\sim 0.1$, Eq.~\eqref{eq:lss_gw_abundance} yields the indicative range
\begin{equation}
    \Omega_{\mathrm{GW}}^{\mathrm{LSS}}
    \sim {\cal O}(10^{-24}) - {\cal O}(10^{-17}).
    \label{eq:lss_gw_amplitude}
\end{equation}

The broad range of this estimate reflects the strong
dependence of the GW emission on the compactness
and anisotropy of the collapsing region. This
estimate characterizes the integrated GW energy
fraction.

The characteristic observed frequency can be
estimated from the dynamical timescale of the
collapsing region,
\begin{equation}
 f_0\sim\frac{1}{2\pi(1+z_{\rm coll})}
 \left(\frac{GM}{R^3}\right)^{1/2},
\end{equation}
where $z_{\rm coll}$ denotes the characteristic
redshift of emission. Since $M\propto R^3$ at
fixed density, the characteristic frequency
depends primarily on the collapse density and
redshift, whereas the GW luminosity depends
strongly on the mass.

Alternatively, the collapse timescale can be
estimated directly from the initial density
perturbation. During matter domination, the
spherical collapse solution gives, to leading
order~\cite{Harada:2022xjp},
\begin{equation}
 t_{\rm coll}\simeq
 \frac{\pi}{H_{\rm ref}
 \delta_{\rm UH,ref}^{3/2}},
\end{equation}
where $\delta_{\rm UH,ref}\simeq
(5/3)\delta_{\rm ref}$ is the initial density
contrast on a uniform-Hubble slice. The
corresponding redshifted inverse collapse time is
\begin{equation}
 \begin{aligned}
 \frac{1}{(1+z_{\rm coll})t_{\rm coll}}
 &\simeq\frac{3\times10^{-18}\,\mathrm{Hz}}
 {1+z_{\rm coll}}\\
 &\quad\times
 \left(\frac{H_{\rm ref}}
 {3\times10^{-16}\,\mathrm{s}^{-1}}\right)
 \left(\frac{\delta_{\rm UH,ref}}{0.1}\right)^{3/2}.
 \end{aligned}
\end{equation}

These analytical estimates provide complementary
physical insight into the characteristic amplitude
and frequency of the GW signal. However, the
maximum compression, the evolution of the
asphericity, and the duration of the main GW burst
are determined by the nonlinear dynamics of the
collapsing region. A quantitative prediction of
both the amplitude and the spectral distribution
of the GW signal therefore requires following the
evolution of the mass quadrupole through shell
crossing and subsequent contractions. In this work,
we achieve this using $N$-body simulations.

\section{Background and linear growth}\label{app:growth}
We use cosmic proper time $t$ and set $a(t_0)=1$. For the flat
radiation--matter--$\Lambda$ background of Eq.~\eqref{eq:friedmann},
the derivatives entering the physical quadrupole are
\begin{align}
 \dot H&=-H_0^2\left(2\Omega_r a^{-4}+\tfrac32\Omega_m a^{-3}\right),\\
 \ddot H&=H_0^2 H\left(8\Omega_r a^{-4}+\tfrac92\Omega_m a^{-3}\right).
\end{align}
We obtain cosmic ages by integrating $\dd t=\dd a/(aH)$. The growing
mode of pressureless matter obeys
\begin{equation}
 D''+\left(2+\frac{\dd\ln H}{\dd\ln a}\right)D'
 -\frac32\Omega_m(a)D=0 ,
 \label{eq:growth-appendix}
\end{equation}
where here primes denote $\dd/\dd\ln a$ and
$\Omega_m(a)=\Omega_m a^{-3}H_0^2/H^2(a)$.
Neglecting radiation, we denote by $G(a)$
the growing solution of Eq.~\eqref{eq:growth-appendix},
normalized such that $G(a)/a\to1$ as $a\to0$.
Its analytical expression is~\cite{Rampf2022}
\begin{equation}
 G(a)=a\,{}_2F_1\!\left(\tfrac13,1;\tfrac{11}{6};-ra^3\right),
 \qquad r=\frac{\Omega_\Lambda}{\Omega_m}.
 \label{eq:hypergeometric}
\end{equation}
Equivalently, with $E(a)=H(a)/H_0$ for this matter--$\Lambda$ background,
\begin{equation}
 G(a)=\frac{5\Omega_m}{2} E(a)\int_0^a
              \frac{\dd a'}{a'^3 E^3(a')}.
\end{equation}
During matter domination $G(a)=a[1-2ra^3/11+16(ra^3)^2/187+
\mathcal O((ra^3)^3)]$. At late times $G$ approaches a constant.
In this limit of negligible radiation the normalization used in the
main text gives $D(a)=G(a)/G(1)$.

In the numerical calculation, we retain homogeneous
radiation and denote by $D_{\rm raw}(a)$ the growing
solution of Eq.~\eqref{eq:growth-appendix}, normalized
such that $D_{\rm raw}(a)\simeq a$ during matter
domination. At early times, when $\Lambda$ is negligible,
the regular M\'esz\'aros solution gives
\begin{equation}
 D_{\rm raw}(a)\simeq a+\tfrac23 a_{\rm eq},
 \quad D'_{\rm raw}(a)\simeq a,
 \quad a_{\rm eq}=\Omega_r/\Omega_m .
\end{equation}
We use these expressions as initial conditions for
the numerical integration and normalize the resulting
growth factor to unity today by setting
$D(a)=D_{\rm raw}(a)/g_0$, where
$g_0=D_{\rm raw}(1)\simeq0.7881$. A patch labelled
$\delta_{0,\rm MD}$ in the figures therefore starts with
$\delta_{\rm ref}=D(a_{\rm ref})\delta_{L,0}$, where
$\delta_{L,0}=g_0\delta_{0,\rm MD}$. The transfer function in
Eq.~\eqref{eq:transfer} supplies the scale dependence of the linear
density spectrum.

The population runs and both illustrated examples use the early
initialization described in Sec.~\ref{sec:settings}. We normally
start at $z_{\rm ref}=40$. For larger deformations we move the
starting epoch earlier, keeping the patch amplitude and shape fixed
and requiring
\begin{align}
 \frac{\Omega_r}{\Omega_m a_{\rm ref}}
  +\frac{\Omega_\Lambda a_{\rm ref}^3}{\Omega_m}&\leq0.1,\\
 \max_i|D(a_{\rm ref})\lambda_i|&\leq0.25 .
\end{align}

The quantity $D(a_{\rm ref})\lambda_i$ is the fractional
shortening of the $i$th axis in the Zel'dovich map relative
to the undeformed sphere, with a negative value corresponding
to stretching. If its magnitude exceeds $0.25$ on any axis
at $z=40$, we keep the amplitude and shape of the patch fixed
and move the starting epoch to a higher redshift satisfying
both conditions above.

\section{Particle dynamics and the illustrated collapses}\label{app:dynamics}\label{app:source}
The semirelativistic particle method follows Ref.~\cite{Escriva2026}.
In units $c=G=1$, the specific canonical momentum is
$\boldsymbol q=a\gamma\boldsymbol v_{\rm pec}$, with
$\gamma=\sqrt{1+q^2/a^2}$. The equations of motion are
\begin{equation}
 \dot{\boldsymbol q}=\boldsymbol F_{\rm pec}/a,\qquad
 \dot{\boldsymbol x}=\boldsymbol q/[a\sqrt{a^2+q^2}].
\end{equation}
The kick integrates $\dd t/a$. The drift integrates
$\dd t/[a\sqrt{a^2+q^2}]$ at fixed momentum. The particles carry the
total Lagrangian mass $M=4\pi\bar\rho_{m0}R_L^3/3$. The peculiar
force of this isolated patch is
\begin{equation}
 \boldsymbol F_{\rm pec}=\boldsymbol F_{\rm pair}
                         -\boldsymbol F_{\rm ref}.
 \label{eq:force}
\end{equation}
The reference field is that of a uniform ball of comoving radius
$R_L$ at the mean matter density. We apply the same spline softening
to the cloud and the reference ball. In the unsmoothed interior
$\boldsymbol F_{\rm ref}=-\Omega_m H_{0,\rm code}^2\boldsymbol x/2$
in code units. The exterior background is homogeneous. We impose
no external tide. In the slow-motion limit, the comoving and
physical equations are
\begin{align}
 \ddot{\boldsymbol x}+2H\dot{\boldsymbol x}
   &=\boldsymbol F_{\rm pec}/a^3 ,\\
 \ddot{\boldsymbol r}
   &=(\ddot a/a)\boldsymbol r+\boldsymbol F_{\rm pec}/a^2,
 \qquad \boldsymbol r=a\boldsymbol x .
\end{align}
Thus the cosmological constant enters through the background
acceleration. The derivatives used to compute the GW emission include
both fields in Eq.~\eqref{eq:force}. We deform a uniform sphere, whose initial peculiar force vanishes, using the Zel'dovich map of
Eq.~\eqref{eq:za}. The length, time and mass units are $R_L$, $R_L/c$
and $c^2R_L/G$. All runs use $\Delta t=0.01t_{\rm ref}$, where
$t_{\rm ref}=t(z_{\rm ref})$. The population spectra and the two nonspherical examples below use $N=3000$
particles per patch and comoving softening $\epsilon=0.05R_L$.
BBKS and SMT share 24,677 configurations, and ESP uses 496 separately
selected configurations.

In Fig.~\ref{fig:spherical} we test our numerical setup with a spherical
patch ($z_{\rm ref}=40$, $\delta_{0,\rm MD}=4$, $N=3000$). The first
minimum of the simulated physical rms radius occurs at
$76.74\,t_{\rm ref}$, $0.50\%$ later than the collapse of a pressureless
sphere evolved from the same initial conditions in the same $\Lambda$CDM
background ($76.36\,t_{\rm ref}$). The dash-dotted curve shows the same
sphere evolved with matter-only forces, which collapses at
$82.60\,t_{\rm ref}$. The earlier collapse in the $\Lambda$CDM case arises
from the contribution of radiation to the deceleration
of the initially expanding patch. Keeping the initial
mass, physical radius, and radial velocity fixed, we
obtain $t_{\rm col}=75.07\,t_{\rm ref}$ for matter
and radiation alone. Including the cosmological
constant delays collapse to $76.36\,t_{\rm ref}$,
as expected. The vertical dotted line marks the matter-era
estimate of Eq.~(35) of Ref.~\cite{Harada:2022xjp},
$t^{\rm (MD)}_{\rm col}=\pi(1+\delta_{\rm UH,ref})/
(H_{\rm ref}\delta^{3/2}_{\rm UH,ref})\simeq83.46\,t_{\rm ref}$, with
$H_{\rm ref}=H(z_{\rm ref})$ and
$\delta_{\rm UH,ref}\simeq(5/3)\delta_{\rm ref}$,
$\delta_{\rm ref}=0.09834$. The agreement with the $\Lambda$CDM dust
solution tests our integration scheme and force calculation.

\onecolumngrid
\noindent\begin{minipage}[t]{.48\textwidth}\vspace{0pt}
\centering
\includegraphics[width=\linewidth]{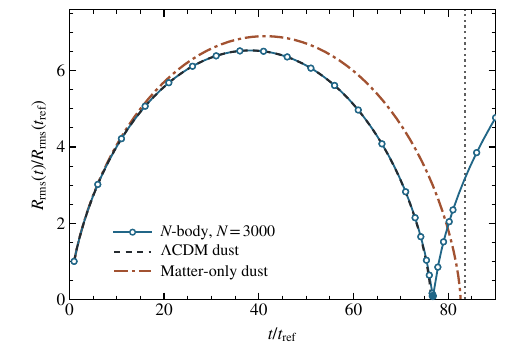}
\appendixfigurecaption{Physical rms radius of a spherical $10^{15}M_\odot$
patch initialized at $z_{\rm ref}=40$ with $\delta_{0,\rm MD}=4$,
$N=3000$ and $\epsilon=0.05R_L$. The filled circle marks the first
radius minimum. The dashed and dash-dotted curves show pressureless
spheres with the same initial mass, radius and radial velocity.}
\label{fig:spherical}
\end{minipage}\hfill
\begin{minipage}[t]{.48\textwidth}\vspace{0pt}

We illustrate the collapse of two nonspherical patches, each with
$M=10^{15}M_\odot$ and $N=3000$ particles. Both start at
$z_{\rm ref}=40$, corresponding to $t_{\rm ref}=64.62\,\mathrm{Myr}$.
The first has ellipticity $e=0.175$, prolateness $p=-0.061$, and
amplitude $\delta_{0,\rm MD}=4$. The second has $e=0.182$,
$p=0.168$, and $\delta_{0,\rm MD}=3.311$.
Figure~\ref{fig:particle-snapshots} shows the first patch, whose
GW luminosity is plotted in Fig.~\ref{fig:emission}. Its projected
particle distribution contracts near the main GW burst and then
re-expands. The colors give the signed radial
peculiar velocity,
$v_r^{\rm pec}=\boldsymbol v_{\rm pec}\cdot\boldsymbol y/|\boldsymbol y|$,
where $\boldsymbol y$ is the physical displacement from the patch
center. Using a separate color scale for each snapshot makes both
infall and outgoing motions visible.
\end{minipage}\par

\medskip
\noindent\begin{minipage}{\textwidth}
\centering
\includegraphics[width=.74\textwidth]{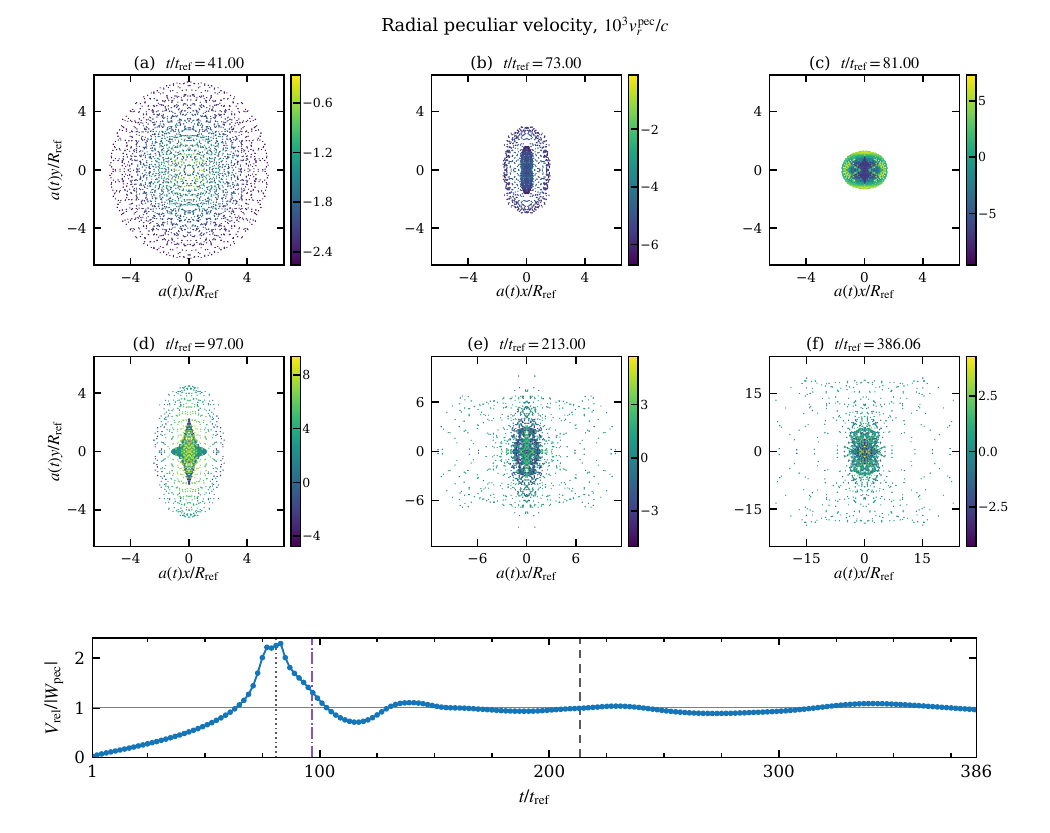}
\appendixfigurecaption{First patch, with $M=10^{15}M_\odot$, $N=3000$, $\delta_{0,\rm MD}=4$, $e=0.175$, and $p=-0.061$. Each snapshot shows all particles projected onto the physical $x$--$y$ plane about the center of mass. Positions are in units of $R_{\rm ref}=a_{\rm ref}R_L$. Color gives the three-dimensional radial peculiar velocity in $10^{-3}c$, with a separate scale for each panel. The first four projections share a spatial scale. The last two widen the field of view to show the patch near today and at $a=2$. The bottom panel follows the virial ratio. Dotted, dash-dotted and dashed lines mark peak power, $t_{99}$ and today, respectively.}
\label{fig:particle-snapshots}
\end{minipage}\par\medskip
\twocolumngrid

Figure~\ref{fig:axes} follows the size and internal motion through
this contraction. The three radii are defined by
$R_i=\sqrt{5s_i}$, where $s_i$ are the ordered eigenvalues of
$\langle\boldsymbol y\boldsymbol y^{\mathsf T}\rangle$. For a
uniform ellipsoid these radii equal the semiaxes. After shell
crossing they measure the spatial extent through the second moments of
the particle distribution. Following Ref.~\cite{Escriva2026}, we define the
virial ratio as
\begin{align}
 \eta_{\rm Virial}&=V_{\rm rel}/|W_{\rm pec}|,\\
 V_{\rm rel}&=\sum_A m_A\frac{|\widetilde{\boldsymbol q}_A|^2}
                        {a^2\widetilde\gamma_A},\\
 W_{\rm pec}&=\frac{1}{a}\sum_A m_A
 (\boldsymbol x_A-\boldsymbol x_{\rm CM})\cdot\boldsymbol F_{{\rm pec},A}.
\end{align}
Here $\widetilde{\boldsymbol q}_A$ is the specific canonical
momentum relative to the particle mean and
$\widetilde\gamma_A=\sqrt{1+|\widetilde{\boldsymbol q}_A|^2/a^2}$.
We evaluate the ratio at snapshots separated by 200 integration steps.
The radii continue to evolve after the ratio first reaches unity
(Sec.~\ref{sec:results}), so this crossing alone cannot date
virialization.

\onecolumngrid
\medskip
\noindent\begin{minipage}{\textwidth}
\centering
\includegraphics[width=.88\textwidth]{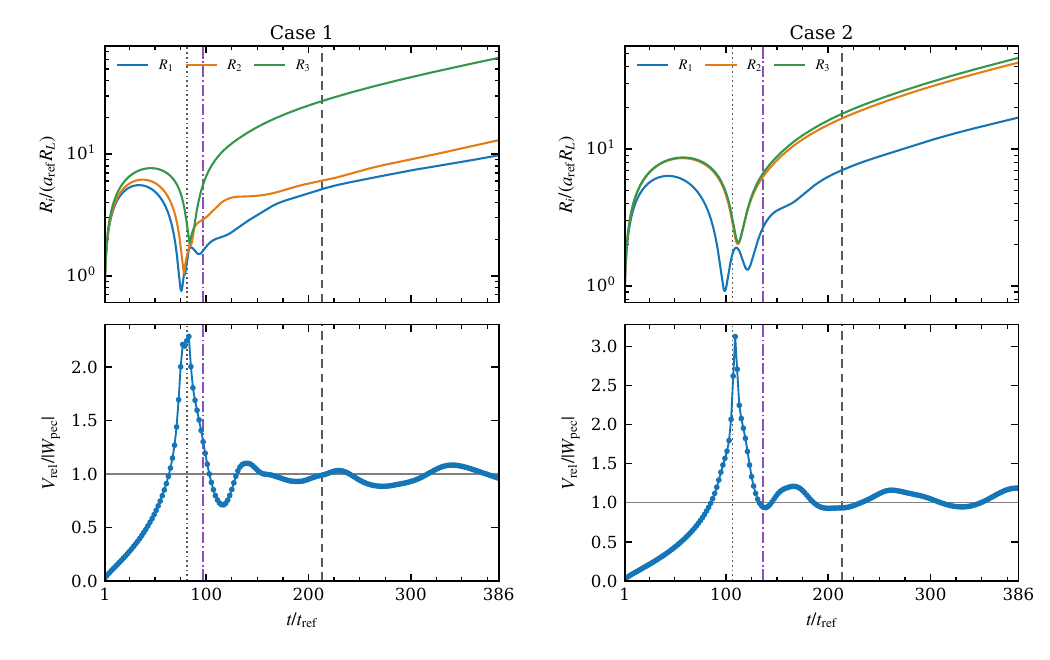}
\appendixfigurecaption{Moment-equivalent physical radii in units of $a_{\rm ref}R_L$ (top) and virial ratio $\eta_{\rm Virial}$ (bottom) for the two $N=3000$ patches. The columns follow the first and second patch, respectively. The vertical lines mark peak GW power (dotted), $t_{99}$ (dash-dotted), and today (dashed).}
\label{fig:axes}
\end{minipage}\par\medskip
\twocolumngrid

Figure~\ref{fig:speeds} shows the distribution of peculiar speeds.
Across the two examples the largest speed at a saved snapshot is
$0.0114c$. A global measure of the strength of the gravitational
field is $\mathcal C_{\rm rms}=2GM/(c^2R_{\rm rms})$, where
$R_{\rm rms}^2=N^{-1}\sum_A|\boldsymbol y_A|^2$. Its largest value,
$2.88\times10^{-4}$, occurs at the initial snapshot, when the patch is
physically smallest. These measurements support the slow-motion and weak-field assumptions on the scale of the patch. The source-size and wave-propagation conditions also depend on frequency.

\onecolumngrid
\medskip
\noindent\begin{minipage}{\textwidth}
\centering
\includegraphics[width=.92\textwidth]{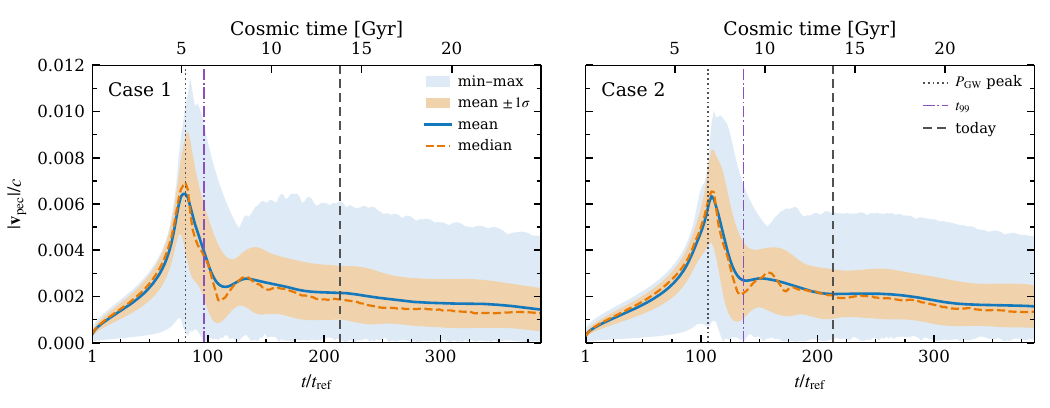}
\appendixfigurecaption{Peculiar speeds of the particles in the two $N=3000$ patches, measured in the cosmological frame. Solid and dashed curves show the mean and median. Shading gives the full particle range and the mean plus or minus one standard deviation at each snapshot. The upper axes give cosmic age. The vertical lines mark peak power, $t_{99}$, and today as in Fig.~\ref{fig:axes}.}
\label{fig:speeds}
\end{minipage}\par\medskip
\twocolumngrid

\section{Quadrupole, observer spectrum, and finite records}\label{app:radiation}
Let $I_{ij}$ be the trace-free comoving quadrupole about
the center of mass. Differentiating the physical quadrupole
$Q_{ij}=a^2I_{ij}$ three times with respect to cosmic
proper time gives
\begin{equation}
 \begin{aligned}
 \dddot{Q}_{ij}=a^2\big[&
 \dddot{I}_{ij}+6H\ddot{I}_{ij}\\
 &+(12H^2+6\dot H)\dot{I}_{ij}\\
 &+(8H^3+12H\dot H+2\ddot H)I_{ij}\big].
 \end{aligned}
\end{equation}
The luminosity in Eq.~\eqref{eq:quadrupole} sums all nine tensor
entries, counting the symmetric off-diagonal components twice.
The figures show the six independent components. The symmetry of
the initially aligned particle load suppresses the off-diagonal terms.
As a check, we also differentiated a fifth-degree spline of the
physical $Q_{ij}$. In the two burst windows the largest discrepancy
from the analytic $\dddot{Q}_{ij}$ was $1.53\times10^{-6}$ of its
full-record peak norm.

We determine the emission endpoint separately for each source from
the record ending at $t_{\rm rec}$,
\begin{equation}
 \int_{t_i}^{t_{99}} P_{\rm GW}\,\dd t
   =0.99\int_{t_i}^{t_{\rm rec}} P_{\rm GW}\,\dd t .
\end{equation}
Figures~\ref{fig:source1} and~\ref{fig:source2} follow the two
$N=3000$ examples to $a=2$ ($t/t_{\rm ref}=386.06$).
The luminosity peaks at $t/t_{\rm ref}=80.91$ ($z=1.16$) and
$106.28$ ($z=0.78$), respectively. At those times $\delta_L$ is
$1.78$ and $1.75$. Each peak precedes the first minimum of the
whole-patch physical rms radius, at $83.24$ and $112.08$ in the
same units. This radius measures the compression of the entire cloud.
Different particle streams can cross earlier. The emission reaches
$t_{99}$ at $96.81\,t_{\rm ref}$ and $136.36\,t_{\rm ref}$,
before today at $213.41\,t_{\rm ref}$. 

\onecolumngrid
\medskip
\noindent\begin{minipage}{\textwidth}
\centering
\includegraphics[width=.78\textwidth]{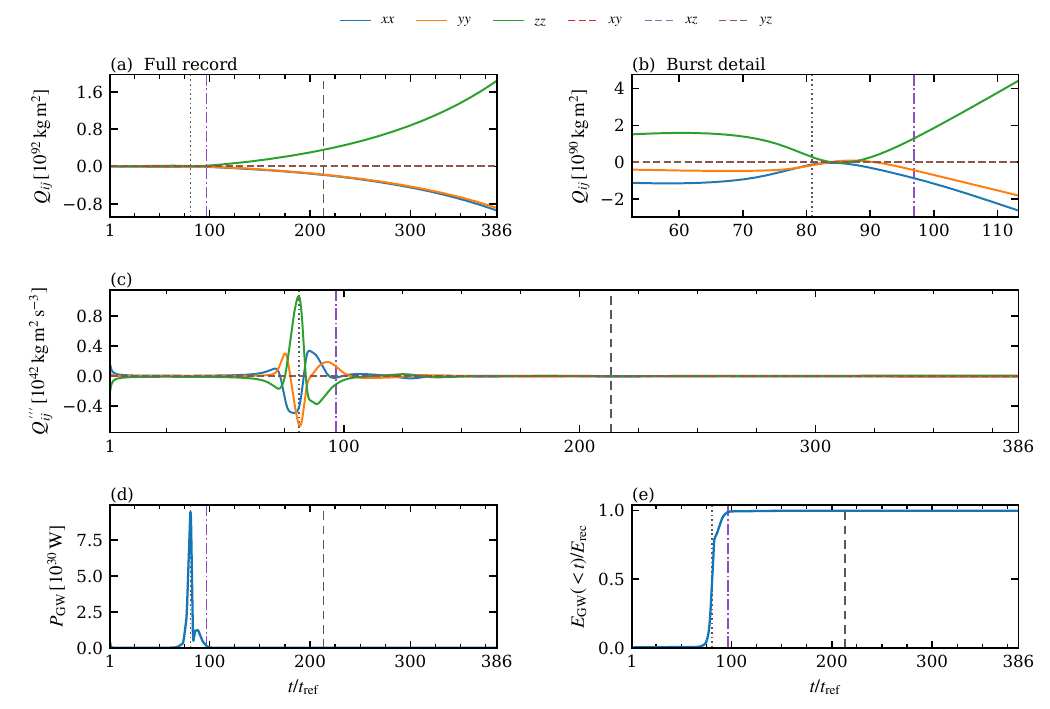}
\appendixfigurecaption{Quadrupole and emission history of the patch in Fig.~\ref{fig:particle-snapshots}. Panels (a) and (b) show the physical $Q_{ij}$ over the full record and near the burst. Panels (c)--(e) give the third derivatives, GW luminosity and cumulative source-frame energy. The latter is divided by the full-record energy $E_{\rm rec}$. Peak power occurs at $t/t_{\rm ref}=80.91$ (dotted) and $t_{99}/t_{\rm ref}=96.81$ (dash-dotted). The vertical dashed line marks today.}
\label{fig:source1}
\end{minipage}\par\medskip

\medskip
\noindent\begin{minipage}{\textwidth}
\centering
\includegraphics[width=.78\textwidth]{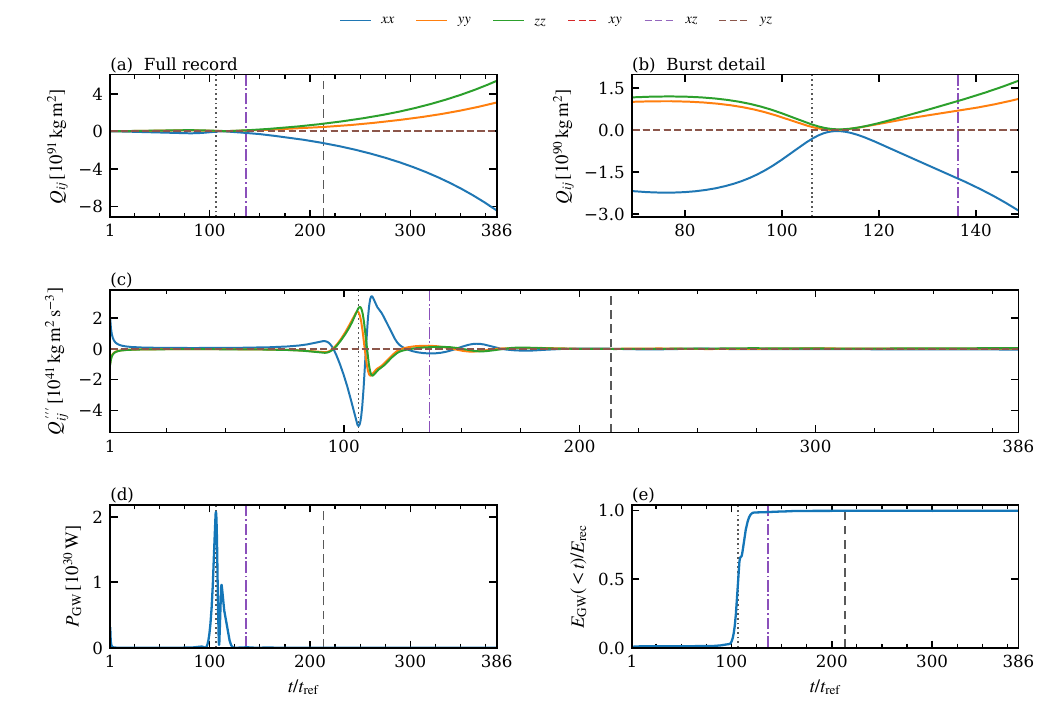}
\appendixfigurecaption{Same quantities as in Fig.~\ref{fig:source1} for the second patch, with $M=10^{15}M_\odot$, $N=3000$, $\delta_{0,\rm MD}=3.311$, $e=0.182$, $p=0.168$ and $z_{\rm ref}=40$. Peak power occurs at $t/t_{\rm ref}=106.28$ and $t_{99}/t_{\rm ref}=136.36$. The late part of the record follows the subsequent particle evolution.}
\label{fig:source2}
\end{minipage}\par\medskip
\twocolumngrid

For the present-day spectrum we integrate to
$t_c=\min(t_{99},t_0)$. Write $u=\int_{t_i}^t\dd t'/a(t')$ for
elapsed conformal time, $U=u(t_c)$ and $g_{ij}(u)=a(t)\dddot{Q}_{ij}(t)$.
Equation~\eqref{eq:observer} uses the positive-frequency transform
$\widetilde g_{ij}(f_0)=\int_0^U g_{ij}(u)e^{-2\pi if_0u}\dd u$.
Parseval's identity for this waveform gives
\begin{equation}
 \int_0^\infty \mathcal E_0(f_0)\,\dd\ln f_0
             =\int_{t_i}^{t_c}a(t)P_{\rm GW}(t)\,\dd t .
\end{equation}
For a short burst with $a(t)\simeq a_{\rm e}$ this reduces to
$\mathcal E_0(f_0)=a_{\rm e}\mathcal E_{\rm e}(f_0/a_{\rm e})$.
The propagation prescription assumes $2\pi f_0/a\gg H$.
At the peak of the ESP spectrum, the early part of the waveforms
with $2\pi f_0/(aH)<10$ ends at $a=0.02575$. Omitting that part
changes the peak-frequency value by $-6.55\times10^{-7}$ in relative
terms within this prescription.

Figure~\ref{fig:slopes} shows the spectra and their logarithmic
slopes. We transform the piecewise-linear observer waveform on a grid of
768 frequencies. For an observer-time record of length $U$ with
sample spacings $\Delta u_i$, $f_0\gtrsim2/U$ and
$f_0\lesssim0.25/\max_i\Delta u_i$ indicate where the record
contains several cycles and the samples resolve them. We use these
as diagnostics. A nonzero change of $\ddot{Q}_{ij}$ between the two
endpoints produces a term proportional to $f_0$ at low frequency.
Nonzero endpoint values of $g_{ij}$ give a frequency-averaged
$f_0^{-1}$ envelope at high frequency. 

\onecolumngrid
\medskip
\noindent\begin{minipage}{\textwidth}
\centering
\includegraphics[width=.86\textwidth]{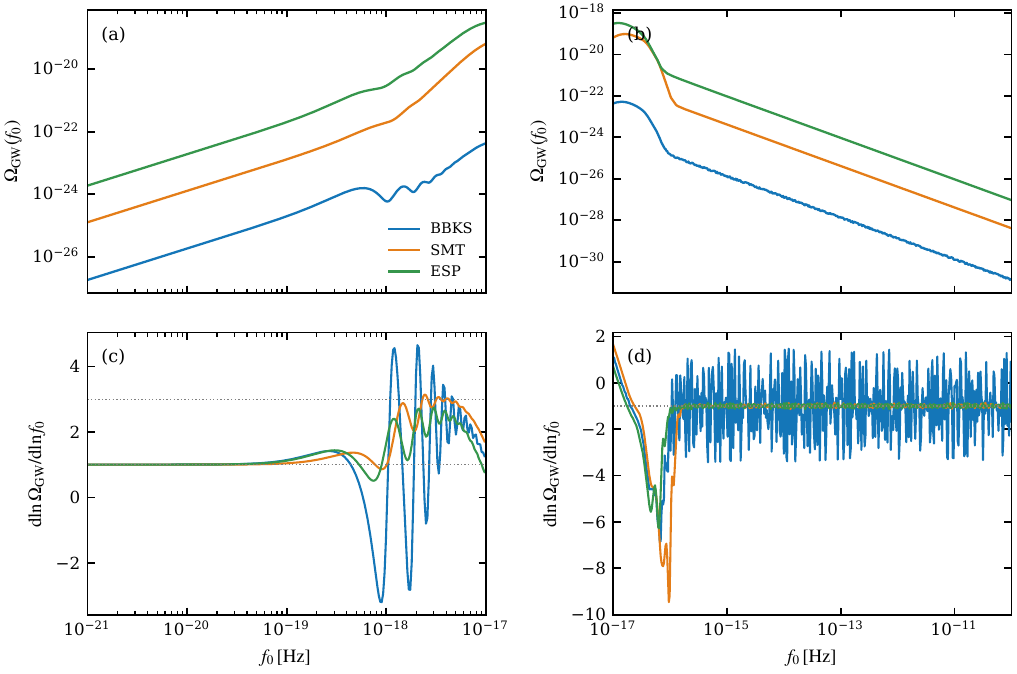}
\appendixfigurecaption{Low- and high-frequency portions of the BBKS, SMT and ESP spectra (top) and their logarithmic slopes (bottom). The horizontal guides indicate slopes $+1$, $+3$ and $-1$. All computed frequencies are shown.}
\label{fig:slopes}
\end{minipage}\par\medskip
\twocolumngrid

\section{Peak statistics for the gravitational potential}\label{app:statistics}\label{app:peaks}

Here we give details of the statistical approach for counting peaks. We write $\mathcal P_{\delta,0}(k)=k^3P_{\delta,0}(k)/(2\pi^2)$
for the present-day linear density variance per $\dd\ln k$. We count
maxima of the negative displacement potential $F=-\Psi$,
with $\delta_{L,0}=-\nabla^2F$, after smoothing
at the Lagrangian radius $R=R_L(M)$. The relevant moments are
\begin{align*}
 \sigma_{1,F}^2(R)&=\int_{k_{\rm IR}}^{k_{\rm UV}}
             \dd\ln k\,\frac{\mathcal P_{\delta,0}(k)}{k^2}W_R^2(k),\\
 \sigma_{2,F}^2(R)&=\int_{k_{\rm IR}}^{k_{\rm UV}}
             \dd\ln k\,\mathcal P_{\delta,0}(k)W_R^2(k),\\
 R_*&=\sqrt3\,\frac{\sigma_{1,F}}{\sigma_{2,F}},\qquad
 x=\frac{\delta_{L,0}}{\sigma_{2,F}} .
\end{align*}
Here $F$ has dimensions of length squared, $\sigma_{1,F}$ has
dimensions of length, and $\sigma_{2,F}$ is dimensionless.
We use the Eisenstein--Hu no-wiggle transfer function with
$T(k\to0)=1$~\cite{EisensteinHu1998}. The scalar band extends from
$k_{\rm IR}=10^{-6}\,\mathrm{Mpc}^{-1}$ to
$k_{\rm UV}=10^4\,\mathrm{Mpc}^{-1}$ for the flat spectrum. Across the adopted mass
range the sharp window $W_R(k)=\Theta(1-kR_L)$ cuts off the
moments at $1/R_L$ before $k_{\rm UV}$. The stored amplitudes and rms values use the early-matter
normalization of Eq.~\eqref{eq:transfer}. Multiplying all of them by
$g_0=D_{\rm raw}(1)$ gives their present-day linear values.
The ratios $x$ and $R_*$ are therefore the same in both conventions.

Marginalizing over potential height gives Eq.~\eqref{eq:bbks-density}
on the domain $x>0$, $0<e<1/2$ and $\max(-e,3e-1)<p<e$. Changing variables to $s=\ln\delta_{L,0}$ introduces the Jacobian $\dd x/\dd s=x$ at fixed mass, so that the factor
$x^8$ in that equation becomes $x^9$ in the integrand. At each of the thirteen
masses we integrate over the measured amplitudes in each finite
$(e,p)$ cell. At each mass from $10^{12}$ to $10^{15}M_\odot$ we refined the
amplitude sampling in all 187 shape cells. Below $10^{12}M_\odot$,
each mass has 65 shape cells, of which selected cells received
additional amplitude samples. The primary
integral extends to $x=8$ where covered by simulations. Selected
stronger runs test $8<x\leq10$. We integrate the absolute peak
density over the measured domain, leaving the weight of unsampled
amplitude tails unassigned. Equation~\eqref{eq:bbks} is the ordinary
sum over $M_i=10^i M_\odot$, $i=3,\ldots,15$
(see Sec.~\ref{sec:statistics}).

\paragraph{Mass dependence of the BBKS peak.}
Consider patches of fixed shape whose collapse and emission follow the
same dimensionless history during matter domination, with the burst
observed in full by today. Denote the scale
factor at collapse by $a_{\rm col}$. At a fixed stage of collapse,
$D(a_{\rm col})\delta_{L,0}$ is then constant. Since $D\propto a$,
$a_{\rm col}\propto\delta_{L,0}^{-1}$. The physical size scales as
$R_{\rm col}\propto a_{\rm col}R_L$, with $R_L\propto M^{1/3}$.
The dynamical time scales as $t_{\rm dyn}\propto
[G\bar\rho_m(a_{\rm col})]^{-1/2}\propto a_{\rm col}^{3/2}$.
Thus two patches at the same collapse density have the same dynamical
time even when their masses differ.

Equation~\eqref{eq:quadrupole} gives $P_{\rm GW}\propto
M^2 R_{\rm col}^4/t_{\rm dyn}^6$. Integrating over a homologous burst
supplies one factor of $t_{\rm dyn}$, and redshifting its energy to
today supplies one factor of $a_{\rm col}$ [Eq.~\eqref{eq:observer}].
The observed burst energy and characteristic frequency therefore scale as

\begin{equation}
 E_{\rm GW,0}\propto M^{10/3}\delta_{L,0}^{5/2},
 \qquad f_{0,\rm char}\propto a_{\rm col}/t_{\rm dyn}
                 \propto\delta_{L,0}^{1/2}.
 \label{eq:md-burst-scaling}
\end{equation}

In Eq.~\eqref{eq:bbks-fixed}, write $\delta_{L,0}=x\sigma_{2,F}(M)$.
At fixed $(x,e,p)$ the peak density in Eq.~\eqref{eq:bbks-density}
depends on mass through $R_*^{-3}(M)$. If the same dimensionless
domain in $(x,e,p)$ is covered at every mass, the burst scaling above
leaves a common spectral shape as a function of
$f_0/[f_\star\sigma_{2,F}^{1/2}(M)]$, where $f_\star$ is a
mass-independent frequency scale. Thus mass can shift the peak through
the typical collapse epoch even though it introduces no separate
frequency scale at fixed amplitude and shape. Taking each curve at its own
maximum then gives
\begin{equation}
 \max_{f_0}\Omega_{\rm BBKS,MD}^{(R_L(M))}(f_0)
 \propto M^{10/3}R_*^{-3}(M)\sigma_{2,F}^{5/2}(M).
 \label{eq:population_mass_scaling}
\end{equation}
The three factors describe the quadrupole energy at fixed amplitude,
the number density of peaks, and the dependence of burst energy on
the typical amplitude. Both spectral moments depend on the filter
cutoff $1/R_L(M)$ even for flat $\mathcal P_\zeta$. In the numerical
calculation a larger mass has a smaller $\delta_{L,0}$ at the same
$x$. Such a patch can reach collapse late or still be expanding today.
The numerical curves use the simulated spectrum through
$\min(t_{99},t_0)$ for each realization [Eq.~\eqref{eq:bbks-fixed}].
Equation~\eqref{eq:population_mass_scaling} is a matter-era scaling
argument.

At fixed mass $M$, each simulation gives the GW spectrum emitted by
a patch of a given initial amplitude and shape. To obtain the
contribution at $R=R_L(M)$, we weight these spectra by the comoving
number density of peaks with the corresponding amplitudes and shapes.
We divide the $(e,p)$ domain into cells $\mathcal C_j$ and use one
simulated shape to represent each cell. At that shape, we sample a
range of amplitudes $s=\ln\delta_{L,0}$.

Since $x=e^s/\sigma_{2,F}(M)$, we have $\dd x=x\,\dd s$ at fixed
mass. The comoving number density of peaks in cell $j$ with
logarithmic amplitude between $s$ and $s+\dd s$ is therefore
$B_j(s)\,\dd s$. If $\mathcal E_{0,j}(f_0;s)$ is the corresponding
single-patch spectrum, the cell weight and the fixed-scale
contribution are
\begin{align}
 B_j(s)&=x\int_{\mathcal C_j}\dd e\,\dd p\,
              \frac{\dd n_R}{\dd x\,\dd e\,\dd p},
 \label{eq:cell-weight}\\
 \Omega_{\rm BBKS}^{(R)}(f_0)
   &=\frac{1}{\rho_{c,0}}\sum_j\int_{\mathcal I_j}
             \dd s\,B_j(s)\,\mathcal E_{0,j}(f_0;s).
 \label{eq:cell-spectrum}
\end{align}
Here $\mathcal I_j$ is the amplitude interval covered by the
simulations in cell $j$, restricted to $x\leq8$. At each frequency
we interpolate $\ln\mathcal E_{0,j}$ linearly in $s$ between adjacent
simulated amplitudes. If either endpoint has zero energy, we
interpolate $\mathcal E_{0,j}$ itself linearly in $s$. We retain
the absolute BBKS number density over the sampled interval.

We tested the amplitude integral in two ways. First, with the
simulated amplitudes held fixed, reducing the quadrature from 16
to 8 points per subinterval changes the summed spectrum by at most
$1.02\times10^{-15}$ of its peak height. Second, we varied the
amplitude sampling. The last two rounds of refinement differ by
at most $0.00283\%$ of the peak height. Keeping every other
amplitude sample and both endpoints in each cell changes the summed
spectrum by up to $3.81\%$ of its peak height. Summing the maximum
absolute change in each cell gives $4.15\%$ of the total peak height.
This exceeded our $2\%$ refinement target when the simulations ended.

We also checked how much of the peak signal comes from patches
that have already undergone a first contraction. At the peak
frequency, $97.0\%$ of the summed BBKS signal comes from amplitude
intervals for which both simulated endpoints reached their first
minimum in physical rms radius by today. This diagnostic uses the
two simulated endpoints of each interval and imposes no additional
cut on the spectrum.

\section{Halo abundance and event rates}\label{app:halo}

We now use the abundance of dark-matter halos to estimate the GW
background. The Sheth--Mo--Tormen (SMT) abundance is motivated by the
excursion-set description of Gaussian initial
perturbations~\cite{ShethTormen1999,ShethMoTormen2001}. At a fixed
epoch the density field is smoothed over successively smaller scales.
The first crossing of a collapse threshold assigns a halo mass to a
matter element. In ellipsoidal collapse the initial shape and shear
affect the collapse time, motivating a mass-dependent threshold.
The SMT multiplicity approximates the resulting mass fraction per
logarithmic interval in peak height $\nu$, with its coefficients
calibrated against halo counts in simulations.

For this calculation we smooth the present-day linear density field
with a real-space top hat,
\begin{align}
 W_{\rm TH}(y)&=3(\sin y-y\cos y)/y^3,\qquad y=kR_L,\\
 \sigma_{\rm TH}^2(M)&=\int\dd\ln k\,\mathcal P_{\delta,0}(k)
 W_{\rm TH}^2(kR_L).
\end{align}
We evaluate the top-hat variance from $k_{\rm IR}$ to
$\min(k_{\rm UV},64/R_L)$. Increasing the numerical cutoff from
$64/R_L$ to $256/R_L$, with $k_{\rm UV}$ held fixed, changes
$\sigma_{\rm TH}(M)$ by less than $1.1\times10^{-6}$ in relative
terms at all sixteen masses tested. At epoch $a$ the rms contrast is $D(a)\sigma_{\rm TH}(M)$ and
$\nu=\delta_c/[D(a)\sigma_{\rm TH}(M)]$, with $\delta_c=1.686$.
The factor $\bar\rho_{m0}/M$ in Eq.~\eqref{eq:st} converts mass
fraction into number density. The logarithmic derivative converts
intervals in $\nu$ into intervals in $M$. The multiplicity is
\begin{align}
 f_{\rm SMT}(\nu)&=A\sqrt{2q/\pi}\,\nu
     [1+(q\nu^2)^{-p}]\,e^{-q\nu^2/2},\\
 A&=[1+2^{-p}\Gamma(\tfrac12-p)/\sqrt{\pi}]^{-1}
 \simeq0.3222 .
\end{align}
We use the fit parameters $q=0.707$ and $p=0.3$ from
Refs.~\cite{ShethTormen1999,ShethMoTormen2001}. The normalization
$A$ follows from $\int_{-\infty}^\infty f_{\rm SMT}(\nu)\,\dd\ln\nu=1$.

The SMT mass function gives the abundance of halos at each epoch.
To estimate the rate of GW-emitting events in Eq.~\eqref{eq:smt},
we divide this abundance by the emission duration
$\tau_{\rm meas}=t_{99}-t_{01}$ measured for each simulated patch.
These times mark the cumulative emission of $1\%$ and $99\%$,
respectively, of the source-frame GW energy in the full stored history. We
identify $t_f=t_{99}$ and average the relative BBKS amplitude and
shape weights over the sources that represent $M$ and $t_f$.
To evaluate the conditional average, write
$\ell=-\ln a(t_f)$ and interpolate $\ell_j(s)=-\ln a_{99,j}(s)$
linearly between adjacent amplitude nodes in each shape cell.
Several amplitudes or shapes can give the same $\ell$. For each
solution $s_b$ of $\ell_{j_b}(s_b)=\ell$, the weight is

\begin{equation}
 w_b(\ell)=\frac{B_{j_b}(s_b)}{|\dd\ell_{j_b}/\dd s|_{s_b}},
 \qquad
 \langle X\rangle_{M,\ell}=\frac{\sum_b w_b X_b}{\sum_b w_b}.
 \label{eq:smt-clock-average}
\end{equation}

The inverse slope is the amplitude interval per unit change of
$\ell$. In Eq.~\eqref{eq:smt} we take
$X_b=\mathcal E_{0,b}/\tau_{{\rm meas},b}$ and multiply its average
by $n_{\rm SMT}(M,t_f)$. We interpolate positive durations in
logarithmic space. The time measure is $|\dd t_f|=\dd\ell/H$ when
integrating from $\ell=0$ towards earlier times. Only represented
completion times with $\ell\geq0$ enter. At each mass the branches
are restricted to the same measured amplitude intervals
$\mathcal I_j$ as in Eq.~\eqref{eq:cell-spectrum}, including the
$x\leq 8$ limit. The mass integral uses
$\Delta\ln M=\ln10$ at the eleven interior mass anchors and
$\tfrac12\ln10$ at each endpoint.
These weights give trapezoidal integration in $\ln M$. Keeping
the same thirteen integrand values and interpolating their logarithms
linearly in $\ln M$ changes the peak from $9.55\times10^{-20}$ to
$5.07\times10^{-20}$. The difference measures sensitivity to the
spacing of the mass samples. If no simulated configuration at a given mass reaches
$t_{99}=t_f$, we exclude that interval of completion
times from the integration. Among the 12,465 histories that reach $t_{99}$ by today, 473 have
$\delta_L(t_{99})<1.5$. These figures count
simulation inputs with equal weight. The GW emission history determines
$t_{99}$. Identifying it with halo formation and converting the
abundance of all halos into an event rate both require assumptions.

\paragraph{Excursion-set peaks.}
In the excursion-set peaks (ESP) calculation, we select a population
of halos at $z=0$ following the approach of Ref.~\cite{Paranjape2013}. The top hat sets the mass, while a Gaussian window $W_G(k)=\exp[-k^2 R_G^2/2]$ smooths the spatial derivatives of the
density. We choose $R_G$ so that
$\langle\delta_G\delta_{\rm TH}\rangle=\sigma_{\rm TH}^2$.
The barrier is $B=\delta_c+\beta\sigma_{\rm TH}$, where $\beta$ is
lognormal with mean $0.5$ and variance $0.25$~\cite{Paranjape2013}. At $a=1$ define
\begin{align}
 b&=B/\sigma_{\rm TH}=\nu+\beta,& x_G&=-\nabla^2\delta_G/\sigma_{2,G},\\
 U_s&=\frac{\dd\delta_{\rm TH}}{\dd\sigma_{\rm TH}},&
 V_*&=(2\pi)^{3/2}
     \left(\sqrt3\,\frac{\sigma_{1,G}}{\sigma_{2,G}}\right)^3 .
\end{align}
Here $\sigma_{j,G}^2=\int\dd\ln k\,k^{2j}
\mathcal P_{\delta,0}(k)W_G^2(k)$. We evaluate the Gaussian and mixed-filter moments over the same
interval as the top-hat variance, from $k_{\rm IR}$ to
$\min(k_{\rm UV},64/R_L)$. The slope $U_s$ measures the
change of the smoothed density as the mass scale varies. Weighting
positive crossings of the barrier gives the comoving abundance per
$\dd\ln M$,
\begin{equation}
 \begin{aligned}
 \Phi_{\rm ESP}(M)
 &=\frac{|\dd\ln\sigma_{\rm TH}/\dd\ln M|}{V_*}
   \int\dd\beta\,p(\beta)\frac{e^{-b^2/2}}{\sqrt{2\pi}}\\
 &\quad\times\int_0^\infty\dd x_G\, F_{\rm pk}(x_G)\,p(x_G|b)\\
 &\quad\times\left\langle (U_s-\beta)_+\mid b,x_G\right\rangle .
 \end{aligned}
\end{equation}
$F_{\rm pk}$ is the density-peak curvature function in Eq.~(A15)
of Ref.~\cite{BBKS1986}, and
$(v)_+=\max(v,0)$. At given $b$, $x_G$ is Gaussian with mean
$\gamma b$ and variance $1-\gamma^2$, where
$\gamma=\langle\delta_{\rm TH}(-\nabla^2\delta_G)\rangle/
(\sigma_{\rm TH}\sigma_{2,G})$. We compute the joint covariances as
$\int\dd\ln k\,\mathcal P_{\delta,0}W_AW_B$ with kernels
$W_{\rm TH}/\sigma_{\rm TH}$, $k^2W_G/\sigma_{2,G}$, and
$(\partial W_{\rm TH}/\partial\ln R_L)/
(\dd\sigma_{\rm TH}/\dd\ln R_L)$ for the density, curvature, and
slope, respectively. For the ESP slope kernel we evaluate
$\dd\sigma_{\rm TH}/\dd\ln R_L$ by differentiating the window inside
the variance integral and applying the same numerical cutoff.
At a crossing $\delta_{\rm TH}/\sigma_{\rm TH}=b$.
For each draw $\beta$ is held fixed along the smoothing trajectory,
so that $\dd B/\dd\sigma_{\rm TH}=\beta$. An upcrossing occurs when
$U_s>\beta$. We retain the conditional scatter of $U_s$ at fixed
height and curvature. Ref.~\cite{Paranjape2013} approximates
the normalized slope by the peak curvature in their published mass
function. Both treatments use a local upcrossing approximation to
first crossing.

For each mass $M$ and barrier parameter $\beta$, we draw the
top-hat deformation tensor $S^{\rm TH}$, the density Hessian
$C_{ij}=-\partial_i\partial_j\delta_G/\sigma_{2,G}$, and the
slope $U_s$ jointly, conditioned on $\delta_{\rm TH}=B$.
At a stationary point of $\delta_G$, a density maximum has three
positive eigenvalues of $C$. Their sum, $\operatorname{tr}C=x_G$,
measures the curvature of the peak. We also require $U_s>\beta$,
so that the smoothed density crosses the collapse barrier from
below as the smoothing mass decreases. The initial shape of the simulated patch comes from $S^{\rm TH}$.
In Fourier space, its components are obtained by applying
$(k_i k_j/k^2)W_{\rm TH}(kR_L)$ to the present-day linear density
field. Its trace is therefore $\delta_{\rm TH}=B=b\sigma_{\rm TH}$.
We use its three eigenvalues in the Zel'dovich map,
Eq.~\eqref{eq:za}, to set the initial particle positions and
peculiar velocities of an isolated patch of mass $M$.

Equation~\eqref{eq:esp} counts each patch in the present-day ESP
population once. Its contribution is the GW energy emitted up to
$\min(t_{99},t_0)$ and redshifted to today. Of the 496 simulated
sources, 255 reach $t_{99}$ after $t_0$ and contribute the part
of their emission that has already occurred by today. We evaluate the source spectra at sixteen masses. These are
$M_i=10^iM_\odot$ for $i=3,\ldots,15$, together with three
intermediate masses at $\log_{10}(M/M_\odot)=14.25$, $14.5$, and
$14.75$. 

At each mass, each replicate starts with $2^{18}$ scrambled Sobol
trial points. We draw $\beta$ from its lognormal distribution and
the remaining variables from their joint Gaussian distribution at
fixed $b=\nu+\beta$. A trial contributes when all three eigenvalues
of $C$ are positive and $U_s>\beta$. Its weight is then
\[
 w=\frac{|\dd\ln\sigma_{\rm TH}/\dd\ln M|}{V_*}
   \frac{e^{-b^2/2}}{\sqrt{2\pi}}\,
   27\det C\,(U_s-\beta).
\]
Here $\det C$ supplies the BBKS peak-counting weight, and
$U_s-\beta$ is the slope of the smoothed density relative to the
barrier at crossing. Trials that fail either condition have zero
weight.

Let $\Phi^{\rm IC}_{ir}$ be the comoving number density per unit
$\ln M$ represented by the allowed initial conditions at mass
$M_i$ in replicate $r$. We obtain it by summing $w$ over trials
that satisfy the matter-era and displacement limits at initialization
and dividing by the total number of trial points, $2^{18}$.
From these eligible trials we draw $N_{ir}$ sources with replacement,
with probability proportional to $w$. The simulated source spectra
can therefore be averaged with equal weights within each replicate.
The contribution per unit $\ln M$ at $M_i$ is
\begin{equation}
 I_i(f_0)=\frac{1}{4\rho_{c,0}}\sum_{r=1}^{4}
          \frac{\Phi^{\rm IC}_{ir}}{N_{ir}}
          \sum_{n=1}^{N_{ir}}\mathcal E_{0,irn}(f_0).
 \label{eq:esp-anchor-average}
\end{equation}
Here $\mathcal E_{0,irn}$ is the redshifted energy per logarithmic
frequency interval of the $n$th source in replicate $r$ at mass $M_i$.

To integrate over mass, we interpolate
$\ln[I_i(f_0)/\Phi_{\rm ESP}(M_i,0)]$ linearly in $\ln M$ at each
frequency. At each integration mass we multiply the interpolated
ratio by $\Phi_{\rm ESP}(M,0)$ and integrate over $\dd\ln M$.
The analytic abundance $\Phi_{\rm ESP}$ is tabulated on a dense
mass grid, with shape-preserving cubic interpolation of its logarithm.

Changing the mass quadrature from twelve to twenty-four points
changes the spectrum by at most $3.70\times10^{-8}$ of its peak
height. The peak obtained with sixteen simulated masses is $0.967$
times that obtained with the thirteen decade masses alone. At fixed
masses, replacing log-linear interpolation of the source response
with shape-preserving cubic interpolation in log space gives
$0.977$ times the adopted peak. The estimated spread from sampling
the ESP population at fixed masses is $5.0\%$ at the peak.

To measure how much of the result comes from the halo abundance,
we repeated Eq.~\eqref{eq:esp} with the present-day SMT mass
function, using the same 496 ESP source histories and the same
conditional weights. The peak decreased from $3.24\times10^{-19}$
to $2.71\times10^{-19}$ at the same frequency,
$1.22\times10^{-17}\,\mathrm{Hz}$. The SMT curve in
Fig.~\ref{fig:population} also uses a different source selection
and converts the halo abundance into an event rate using the
measured emission duration.

\begin{figure*}[t]
  \centering
  \includegraphics[width=\textwidth]
    {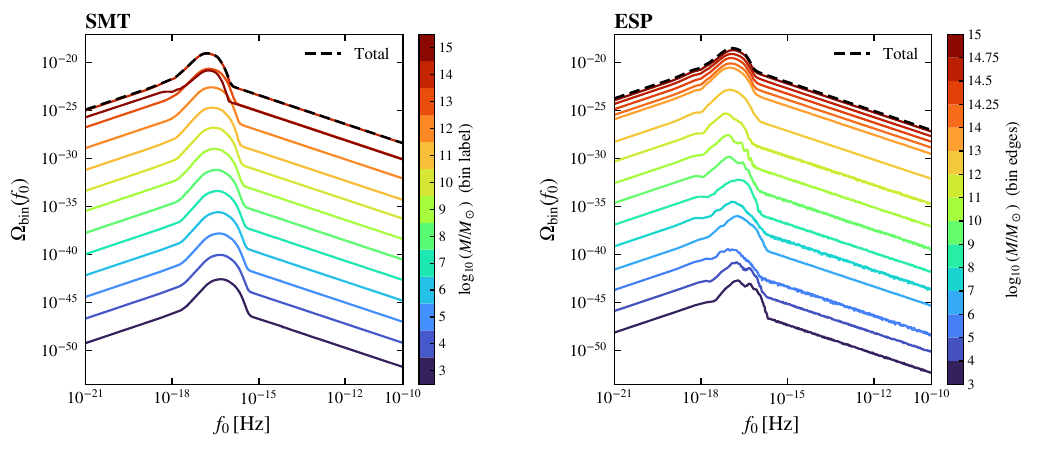}
  \caption{Mass contributions to the SMT (left) and ESP (right)
  spectra for the flat primordial curvature spectrum. In the SMT
  panel, the color bar gives the mass used to label each bin.
  In the ESP panel, the edges of each color band give the lower
  and upper limits of the mass interval. The dashed line in each
  panel is the sum of the colored curves.}
  \label{fig:smt-esp-mass-contributions}
\end{figure*}

Figure~\ref{fig:smt-esp-mass-contributions} shows the mass
contributions to the two halo-based spectra (see Sec.~\ref{sec:results}).

\clearpage\bibliography{references}

@article{Carbone2006,
  author={Carbone, Carmelita and Baccigalupi, Carlo and Matarrese, Sabino},
  title={Stochastic gravitational wave background from cold dark matter halos},
  journal={Phys. Rev. D}, volume={73}, pages={063503}, year={2006},
  doi={10.1103/PhysRevD.73.063503},
  eprint={astro-ph/0509680}, archivePrefix={arXiv}
}

@article{DalianisKouvaris2021,
  author = {Dalianis, Ioannis and Kouvaris, Chris},
  title = {Gravitational waves from density perturbations in an early matter domination era},
  journal = {JCAP},
  volume = {2021}, number = {07},
  pages = {046},
  year = {2021},
  doi = {10.1088/1475-7516/2021/07/046},
  eprint = {2012.09255},
  archivePrefix = {arXiv}
}

@article{Eggemeier2023,
  author = {Eggemeier, Benedikt and Niemeyer, Jens C. and Jedamzik, Karsten and Easther, Richard},
  title = {Stochastic gravitational waves from post-inflationary structure formation},
  journal = {Phys. Rev. D},
  volume = {107},
  pages = {043503},
  year = {2023},
  doi = {10.1103/PhysRevD.107.043503},
  eprint = {2212.00425},
  archivePrefix = {arXiv}
}

@article{Fernandez2024,
  author = {Fernandez, Nicolas and Foster, Joshua W. and Lillard, Benjamin and Shelton, Jessie},
  title = {Stochastic gravitational waves from early structure formation},
  journal = {Phys. Rev. Lett.},
  volume = {133},
  pages = {111002},
  year = {2024},
  doi = {10.1103/PhysRevLett.133.111002},
  eprint = {2312.12499},
  archivePrefix = {arXiv}
}

@article{DalianisKouvaris2024,
  author = {Dalianis, Ioannis and Kouvaris, Chris},
  title = {Gravitational waves from collapse of pressureless matter in the early universe},
  journal = {JCAP},
  volume = {2024}, number = {10},
  pages = {006},
  year = {2024},
  doi = {10.1088/1475-7516/2024/10/006},
  eprint = {2403.15126},
  archivePrefix = {arXiv}
}

@article{Escriva2026,
  author={Escriv{\`a}, Albert and Harada, Tomohiro and Kohri, Kazunori and Terada, Takahiro and Yoo, Chul-Moon},
  title={Gravitational wave emission from nonspherical collapse in an early matter-dominated era using {N}-body simulations},
  journal={JCAP}, volume = {2026}, number = {10}, pages={017}, year={2026},
  doi={10.1088/1475-7516/2026/10/017},
  eprint={2605.04487}, archivePrefix={arXiv}, primaryClass={astro-ph.CO}
}

@article{Thorne1980,
  author = {Thorne, Kip S.},
  title = {Multipole expansions of gravitational radiation},
  journal = {Rev. Mod. Phys.},
  volume = {52},
  pages = {299},
  year = {1980},
  doi = {10.1103/RevModPhys.52.299}
}

@article{GoodmanBinney1983,
  author = {Goodman, Jeremy and Binney, James},
  title = {Gravitational collapse of pressureless inhomogeneous spheroids},
  journal = {Mon. Not. R. Astron. Soc.},
  volume = {203},
  pages = {265--277},
  year = {1983},
  doi = {10.1093/mnras/203.2.265}
}

@article{Pueblas2009,
  author = {Pueblas, Sebastian and Scoccimarro, Roman},
  title = {Generation of vorticity and velocity dispersion by orbit crossing},
  journal = {Phys. Rev. D},
  volume = {80},
  pages = {043504},
  year = {2009},
  doi = {10.1103/PhysRevD.80.043504},
  eprint = {0809.4606},
  archivePrefix = {arXiv}
}

@article{Rampf2021,
  author = {Rampf, Cornelius},
  title = {Cosmological {Vlasov--Poisson} equations for dark matter: Recent developments and connections to selected plasma problems},
  journal = {Rev. Mod. Plasma Phys.},
  volume = {5},
  pages = {10},
  year = {2021},
  doi = {10.1007/s41614-021-00055-z},
  eprint = {2110.06265},
  archivePrefix = {arXiv}
}

@article{Zeldovich1970,
  author={Zel'dovich, Ya. B.},
  title={Gravitational Instability: An Approximate Theory for Large Density Perturbations},
  journal={Astron. Astrophys.}, volume={5}, pages={84--89}, year={1970}
}

@article{Linder2005,
  author = {Linder, Eric V.},
  title = {Cosmic growth history and expansion history},
  journal = {Phys. Rev. D},
  volume = {72},
  pages = {043529},
  year = {2005},
  doi = {10.1103/PhysRevD.72.043529},
  eprint = {astro-ph/0507263},
  archivePrefix = {arXiv}
}

@article{Caprini2018,
  author = {Caprini, Chiara and Figueroa, Daniel G.},
  title = {Cosmological backgrounds of gravitational waves},
  journal = {Class. Quantum Grav.},
  volume = {35},
  pages = {163001},
  year = {2018},
  doi = {10.1088/1361-6382/aac608},
  eprint = {1801.04268},
  archivePrefix = {arXiv}
}

@article{Planck2020,
  author = {Aghanim, N. and others},
  title = {{Planck} 2018 results. {VI}. Cosmological parameters},
  journal = {Astron. Astrophys.},
  volume = {641},
  pages = {A6},
  year = {2020},
  doi = {10.1051/0004-6361/201833910},
  collaboration = {Planck Collaboration},
  eprint = {1807.06209},
  archivePrefix = {arXiv}
}

@article{EisensteinHu1998,
  author={Eisenstein, Daniel J. and Hu, Wayne},
  title={Baryonic Features in the Matter Transfer Function},
  journal={Astrophys. J.}, volume={496}, pages={605--614}, year={1998},
  doi={10.1086/305424}, eprint={astro-ph/9709112}, archivePrefix={arXiv}
}

@article{BBKS1986,
  author={Bardeen, James M. and Bond, J. Richard and Kaiser, Nick and Szalay, Alexander S.},
  title={The Statistics of Peaks of Gaussian Random Fields},
  journal={Astrophys. J.}, volume={304}, pages={15--61}, year={1986},
  doi={10.1086/164143}
}

@article{ShethTormen1999,
  author = {Sheth, Ravi K. and Tormen, Giuseppe},
  title = {Large-scale bias and the peak background split},
  journal = {Mon. Not. R. Astron. Soc.},
  volume = {308},
  pages = {119--126},
  year = {1999},
  doi = {10.1046/j.1365-8711.1999.02692.x},
  eprint = {astro-ph/9901122},
  archivePrefix = {arXiv}
}

@article{ShethMoTormen2001,
  author={Sheth, Ravi K. and Mo, H. J. and Tormen, Giuseppe},
  title={Ellipsoidal collapse and an improved model for the number and spatial distribution of dark matter haloes},
  journal={Mon. Not. R. Astron. Soc.}, volume={323}, pages={1--12}, year={2001},
  doi={10.1046/j.1365-8711.2001.04006.x},
  eprint={astro-ph/9907024}, archivePrefix={arXiv}
}

@article{Paranjape2013,
  author = {Paranjape, Aseem and Sheth, Ravi K. and Desjacques, Vincent},
  title = {Excursion set peaks: a self-consistent model of dark halo abundances and clustering},
  journal = {Mon. Not. R. Astron. Soc.},
  volume = {431},
  pages = {1503--1512},
  year = {2013},
  doi = {10.1093/mnras/stt267},
  eprint = {1210.1483},
  archivePrefix = {arXiv}
}

@article{LiCooray2006,
  author={Li, Chao and Cooray, Asantha},
  title={Weak Lensing of the Cosmic Microwave Background by Foreground Gravitational Waves},
  journal={Phys. Rev. D}, volume={74}, pages={023521}, year={2006},
  doi={10.1103/PhysRevD.74.023521}, eprint={astro-ph/0604179}, archivePrefix={arXiv}
}

@article{Rampf2022,
  author={Rampf, Cornelius and Schobesberger, Sonja Ornella and Hahn, Oliver},
  title={Analytical growth functions for cosmic structures in a {$\Lambda$CDM} Universe},
  journal={Mon. Not. R. Astron. Soc.}, volume={516}, pages={2840--2850}, year={2022},
  doi={10.1093/mnras/stac2406}, eprint={2205.11347}, archivePrefix={arXiv}
}

@misc{Phinney2001,
  author = {Phinney, E. Sterl},
  title = {A Practical Theorem on Gravitational Wave Backgrounds},
  year = {2001},
  eprint = {astro-ph/0108028},
  archivePrefix = {arXiv}
}

@article{Harada:2022xjp,
  author  = {Harada, Tomohiro and Kohri, Kazunori and Sasaki, Misao
             and Terada, Takahiro and Yoo, Chul-Moon},
  title   = {Threshold of primordial black hole formation against
             velocity dispersion in matter-dominated era},
  journal = {JCAP},
  volume  = {02},
  pages   = {038},
  year    = {2023},
  doi     = {10.1088/1475-7516/2023/02/038},
  eprint  = {2211.13950},
  archivePrefix = {arXiv},
  primaryClass  = {astro-ph.CO}
}
\end{document}